\documentclass[twocolumn,trackchanges]{aastex701}
\usepackage{booktabs}
\usepackage{multirow}
\usepackage{graphicx}
\usepackage{amsmath}
\usepackage{subcaption}
\usepackage{tabularx}
\usepackage{booktabs}
\usepackage{array}
\usepackage{makecell}
\usepackage{float}
\usepackage[utf8]{inputenc}
\usepackage{textcomp}
\usepackage{hyperref}

\begin{document}

\title{Unveiling the Jet Physics of 1ES 1959+650 through X-ray Polarization and Multiwavelength SED Modeling}

\author[orcid=0009-0005-9678-160X] {Tannu Kumari} 
\affiliation {Department of Physics, Institute of Science, Banaras Hindu University, Varanasi, India, 221005}
\affiliation {Aryabhatta Research Institute of Observational Sciences, Nainital, Uttarakhand, 263001}
\email{mandaltannu17@gmail.com}

\author[orcid=0009-0008-3960-1213]{Joysankar Majumdar}
\affiliation{Astronomical Observatory, University of Warsaw, Al. Ujazdowskie 4, 00-478 Warsaw, Poland}
\email{joysankarmajumdar@gmail.com}

\author[orcid=0000-0002-1173-7310]{Raj Prince}
\affiliation {Department of Physics, Institute of Science, Banaras Hindu University, Varanasi, India, 221005}
\email[show]{priraj@bhu.ac.in}
\correspondingauthor{Raj Prince}
 
\begin{abstract}
We present an X-ray polarization study of the high-synchrotron-peaked blazar 1ES 1959+650, combining Imaging X-ray Polarimetry Explorer (IXPE) observations in the 2-8 keV band with broadband spectral energy distribution (SED) modeling to understand the origin of its X-ray polarization. We used model-independent (PCUBE) and model-dependent (spectropolarimetry) methods for the analysis and has observed the highest degree of polarization on August 14, 2023, which was $\Pi_X = 12.19 \pm 0.66\%$ (PCUBE) and $\Pi_X = 12.44 \pm 0.96\%$ (Spectropolarimetry). The X-ray polarization detected was greater than the average optical polarization recorded over the span of $10$ years between $2008$ and $2018$. The parameters derived, such as $\psi_X$,$\Pi_X$, flux, and spectral index, are found to be highly variable within the duration of the total observations. To investigate the cause of variation in the polarization properties during each epoch, we analyzed the multi-wavelength light curve of 1ES 1959+650 over the period from MJD~59600 to MJD~61041. We performed broadband SED modeling for all states corresponding to the IXPE observation period using a one-zone leptonic model and the corresponding variations in jet parameters were examined and linked with X-ray polarization parameters. Our results associate the higher degree of X-ray polarization with the higher magnetic field strength and lower Doppler boosting. Also, the X-ray polarization shows a positive correlation with X-ray flux. A similar study needs to be performed on the number of objects to confirm whether the trend is global or specific to this source.

\end{abstract}


\section{INTRODUCTION} 

Active galactic nuclei (AGNs) are one of the most luminous objects in the Universe. They are highly energetic nuclei of galaxies that contain supermassive black holes (SMBHs) at their centers that undergo active mass accretion. An AGN is generally composed of three primary components: a central SMBH, a thermal accretion disk surrounding the black hole, and, in the case of jetted-AGN, a pair of relativistic jets perpendicular to the plane of the disk, while the non-jetted AGN lacks the relativistic jet. Some observations also indicate the presence of gas clouds above the accretion disk, known as the broad-line region (BLR), along with a torus-like structure composed of dust, known as the Dusty Torus (DT), that obscures the inner region of the AGN \citep{Urry_1995}. Jets of jetted AGNs are randomly oriented throughout the observed universe. Those AGNs whose jets are aligned close to the line of sight toward Earth are classified as blazars \citep{1995PASP..107..803U}. Particles in these jets are accelerated to energies beyond $ 10^\mathrm{10}$ eV, producing non-thermal emission from radio waves to highly energetic $\gamma$-rays \citep{refId0, 1997ARA&A..35..445U}. Thermal emission from the accretion disk also contributes to the observed radiation. Blazars show high variability on timescales of minutes to years across the entire electromagnetic spectrum \citep{2007ApJ...664L..71A, 2013MNRAS.436.1530R, 2019NewAR..8701541H, Goyal_2022, 2025JHEAp..4800402M}. Various processes such as synchrotron radiation, Inverse-compton scattering \citep{1997ApJS..109..103D}, magnetic reconnection \citep{Romanova_1998, 10.1093/mnras/stx2530, Kagan2015}, relativistic shocks \citep{Sironi2015, Nishikawa_2003}, stochastic particle acceleration \citep{katarzy} and turbulence can occur inside the jets, which leads to energizing the particles. These energized particles further radiate across the entire electromagnetic spectrum. In the case of relativistic magnetic reconnection, various oppositely directed magnetic fields come together forming current sheet, rearrange their magnetic pattern, producing a large amount of magnetic energy \citep{pino2011particleaccelerationmagneticreconnection}. It is found that magnetic reconnection is more efficient in accelerating particles than shocks, where the magnetization level is high \citep{Sironi_2014}, but shocks can be more efficient in regions where the magnetization is low \citep{10.1093/mnras/stv641}.

The broadband spectral energy distribution (SED) of blazars shows two emission components \citep{1980ApJ...235..386M, 1996ApJ...463..444S, 1981ApJ...243..700K}. The lower energy component originates from synchrotron emission produced by relativistic electrons moving within the magnetic field of the jet \citep{10.1093/mnras/stv1501, 1982ApJ...253...38U}. The higher energy peak is dominated by inverse Compton scattering, where the seed photons involved in the process either originate within the jet through synchrotron emission, known as synchrotron self-Compton (SSC) \citep{2009ApJ...704...38S}, or from external regions such as the disk, BLR or DT, known as external Compton (EC; \citealt{1992A&A...256L..27D, 1994ApJ...421..153S}). Some studies where neutrino detection from blazars is reported \citep{Mastichiadis_2021, 10.1093/mnras/stv1467} also suggested that the high-energy component can be explained by hadronic processes such as proton-proton, proton-photon interaction, and proton synchrotron \citep{10.1046/j.1365-8711.2002.05292.x,2025JHEAp..4800402M}. 

Based on the presence of emission lines, blazars are categorized into two subclasses: flat-spectrum radio quasars (FSRQs) and BL Lacertae (BL Lacs) \citep{Padovani_2007}. Depending on the peak frequency ($\nu_p$) of the synchrotron component in the broadband SED, blazars are further categorized into low synchrotron peaked (LSP) blazars with $\nu_p < 10^{14}$ Hz, intermediate synchrotron peaked (ISP) blazars with $10^{14}\,\mathrm{Hz} < \nu_p < 10^{15}\,\mathrm{Hz}$, and high synchrotron peaked (HSP) blazars with $\nu_p > 10^{15}$ Hz \citep{2010ApJ...716...30A}. 
BL Lac objects are further classified based on the location of the peak frequency. These subclasses include low BL Lac (LBL) objects with peak frequency below $10^{14}$ Hz, intermediate BL Lac (IBL) objects with peak frequency between $10^{14}$--$10^{15}$ Hz, high BL Lac (HBL) objects with peak frequency above $10^{15}$ Hz, and extreme high BL Lac (EHBL) objects with peak frequency above $10^{16}$ Hz.

In HBL-type sources including Mrk 421, Mrk 501, 1ES 1959+650, and PKS 2155–304 etc, the synchrotron peaks in X-ray energy range \citep{Sinha_Mkn421_2016} and it becomes important for the X-ray polarization studies because it can help to probe the particle acceleration at work. \cite{2021Galax...9...37T} proposed that X-ray polarization can help to distinguish various acceleration processes. In fact, \cite{2022Natur.611..677L} suggests the shock as the most important phenomenon of particle acceleration in jets of blazars.  
1ES 1959+650 is a BL Lac object at a redshift of $z=0.048$ \citep{1996ApJS..104..251P} and it belong to a HBL type source \citep{Holder_2003}. It is considered one of the brightest X-ray sources \citep{2024ApJ...963....5E}. It is among the first blazars from which TeV $\gamma$-rays have been detected \citep{Holder_2003}. Due to its bright X-ray emission, it was among the first objects observed by the IXPE \citep{2024ApJ...963....5E}. The radio-to-X-ray emission from 1ES 1959+650 is considered to originate from synchrotron radiation by relativistic electrons cooling in the jet’s magnetic field \citep{2024ApJ...963....5E}. Synchrotron radiation is intrinsically polarized \citep{Sciaccaluga_2025, 1965ARA&A...3..297G}. If the magnetic field contains a random component $B_r$, the observed degree of polarization decreases by a factor of $B_0^2 /(B_0^2 + B_r^2)$, where $B_0$ represents the strength of the ordered magnetic field component \citep{Errando_2024}. In blazars, this disordered magnetic field component weakens the polarization signal, reducing it from a theoretical maximum of nearly $75\%$ to typically observed values ranging from a few percent to several tens of percent \citep{10.1093/mnras/staa3777, galaxies9020027}. 

In this work, we also connect the X-ray polarization observations with the broadband SED parameters of the corresponding epoch to understand the origin of the change in polarization and its connection with the physical parameters. 

The paper is organized as follows: In Section 2, we discuss the multiwavelength data analysis. In Sections 3 \& 4, results and conclusions are presented. 

\section{OBSERVATION and DATA ANALYSIS}

\subsection{IXPE}

The IXPE \citep{2022JATIS...8b6002W} is a small explorer mission launched by NASA on December 9, 2021, in partnership with the Italian Space Agency (ASI). It was placed into a nearly circular orbit at an altitude of 600 km. It offers imaging, polarimetric, and spectral observations in the 2--8 keV energy band. It is equipped with three identical, co-aligned X-ray telescopes, each comprising a mirror assembly paired with a detector, enabling them to observe the same astronomical source simultaneously. These three detectors are named as DU1, DU2, and DU3 \citep{Baldini_2021}. 
IXPE started observing 1ES 1959+650 on May 3, 2022. From May 2022 to November 2025, it observed the object during various epochs with the net exposure time ranging from $\sim 50$ ks to $\sim 300$ ks. We first downloaded the data from \texttt{HEASARC} data archive \footnote{\url{https://heasarc.gsfc.nasa.gov/cgi-bin/W3Browse/w3browse.pl}}. For our scientific analysis, we used Level~2 event files that had been cleaned and calibrated. The cleaned Level~2 event files were initially processed using the background rejection method \citep{2023AJ....165..143D}. These level-2 event files contain polarization information in the form of Stokes parameters (I, Q, and U). These files were analyzed using the \texttt{IXPEOBSSIM v31.0.3}\footnote{\url{https://ixpeobssim.readthedocs.io/en/latest/}} \citep{Baldini_2022} software package to obtain the polarization parameters for each individual observation. To extract the source counts from all three detector units (DUs), we defined a circular region with a radius of $60''$ using \texttt{SAOImageDS9} software. For background estimation, an annular region with inner radius $120''$ and outer radius $240''$ was selected for each DU.
\vspace{-0.4cm}
\subsubsection{Polarimetry} 
For the polarimetric analysis, the \texttt{xpselect} tool was first employed to extract photons from the source and background regions. Polarization cubes for the three detector units (DUs) are then produced using the \texttt{PCUBE} algorithm through the \texttt{xpbin} task. Various polarization parameters such as minimum detectable polarization at 99\% significance ($\mathrm{MDP}_{99}$), polarization degree ($\Pi_X$), polarization angle ($\psi_X$), and their associated errors in the 2--8 keV band are then extracted using \texttt{xpbinview} task. The log of observed parameters with their one-sigma error is given in Table \ref{tab:table1}.

\subsubsection{Spectropolarimetry}
The result obtained using the polarimetric analysis is verified by performing a spectropolarimetric analysis. For the spectropolarimetric study, the I, Q, and U spectra were generated for both the source and the background for each of the three DUs. A script named \texttt{ixpestartx} was used for the extraction of the Stokes spectras \citep{dimarco2026hitchhikersguideixpedata}. The spectral fitting is then done using \texttt{XSPEC} \citep{1999ascl.soft10005A}. After extraction, the I, Q, and U spectra are then rebinned using the \texttt{grppha} task. All the I spectra were rebinned with a minimum count of 30 while for Q and U spectra, a constant binning of 3 bins(120 eV) is used to reduce the uncertainties. 
For the spectral fitting process, we employed an absorbed single power-law model combined with a multiplicative polarization component (polconst), within the \texttt{xspec} environment. In \texttt{xspec} syntax, the model is represented as: 
\\
\\\texttt{constant $\ast$ Tbabs $\ast$ (polconst $\ast$ powerlaw)}
\\
\\In this formulation, the constant term accounts for the inter-calibration constant for each detector. \texttt{TBabs} component models the Galactic hydrogen column density \citep{bharathan2024detectionxraypolarizationhigh}. The hydrogen column density ($N_H$) was fixed during the fitting. For 1ES 1959+650 $N_H$ is taken as $1 \times 10^{21}$ $\mathrm{cm}^{-2}$\citep{2005A&A...440..775K,1990ARA&A..28..215D,2016A&A...594A.116H}. The polarization model component \texttt{polconst} assumes a uniform polarization degree and angle across the selected energy range. This model was simultaneously applied to the I, Q, and U spectra obtained from all three detector units (DUs). The best-fit spectra obtained along with their residues are given in Figure \ref{fig:spectra_and_residue}. The best-fit parameters with their 1-sigma error are noted in Table \ref{tab:table1}. 

\subsection{FERMI-LAT}

Fermi-LAT is a $\gamma$-ray telescope \citep{Atwood_2009} launched by NASA on June $11,2008$. It was placed into a low Earth orbit with an approximate altitude of $565$ km and an inclination of $25.6^\circ$. Its primary aim is to detect highly energetic $\gamma$-ray events. The Archival data from Fermi-LAT has been downloaded through the official Fermi Science Tools website\footnote{\url{https://fermi.gsfc.nasa.gov/cgi-bin/ssc/LAT/LATDataQuery.cgi}}. For any selected observation period, the data package includes photon event files and spacecraft (SC) files. The event file records individual photon detections along with their corresponding observation times. The SC file provides detailed information about the satellite pointing direction and orbital position, including intervals when the spacecraft traverses the South Atlantic Anomaly (SAA), a region known for enhanced charged-particle background. 
We compiled the data from MJD 59600 to MJD 61041 and analyzed it using the \texttt{FERMIPY}\footnote{\url{https://fermipy.readthedocs.io/en/latest/}} \citep{Wood:2017TJ}, a Python-based package combining all \texttt{Fermi Science Tools} steps to analyze the $\gamma$-ray data. We selected the energy range between $0.1-500$ GeV. We selected all SOURCE-class events (\texttt{evclass = 128} and \texttt{evtype = 3}) within a circular region of interest (ROI) centered on the source, with a radius of $15^\circ$. A standard zenith-angle cut of $< 90^\circ$ and the data-quality filter \texttt{(DATA\_QUAL > 0) \&\& (LAT\_CONFIG == 1)} were applied to define the good time intervals (GTIs). We included the Galactic gamma-ray emission from \texttt{gll\_iem\_v07.fits} diffusion model and isotropic extra-galactic gamma-ray emission from \texttt{iso\_P8R3\_SOURCE\_V3\_v1.txt} while modeling the source. We produced the light curve from MJD 59600 to MJD 61041 using the \texttt{lightcurve} module.

\subsection{SWIFT-XRT/UVOT}

Neil Gehrels Swift Observatory is a multi-wavelength observatory launched by NASA on November 20, 2004, in low Earth orbit at an altitude of 550 km to study science related to gamma-ray bursts and their afterglow. It comprises three telescopes: Burst Alert Telescope (BAT), X-ray Telescope (XRT), and Ultraviolet/Optical Telescope (UVOT). The X-ray telescopes, XRT and BAT, work in the energy ranges of 0.3-10 keV and 3-150 keV, respectively. 

\textbf{XRT}: We used an online tool named Swift-XRT data products generator \footnote{\url{https://www.swift.ac.uk/user_objects/index.php}} to produce the spectrum from MJD 59600 to MJD 61041 \citep{10.1111/j.1365-2966.2009.14913.x}. The spectra was fitted using power law providing flux and flux error corresponding to each observation from MJD 59600-61041. These data were used to produce the X-ray light curve of 1ES 1959+650. We employed power law to produce the result.

\textbf{UVOT}: The UVOT instrument onboard Swift observed 1ES 1959+650 using three optical filters (U, B, V) and three ultraviolet filters. We first downloaded the UVOT data from the \texttt{HEASARC} Data Archive \footnote{\url{https://heasarc.gsfc.nasa.gov/cgi-bin/W3Browse/w3browse.pl}}. We have image files corresponding to each filter for every observation ID. Every image file is opened in DS9, and the source region of size $6"$ and background region of size $10"$ are selected. We run \texttt{UVOTSOURCE} for each band separately. This produces the output magnitude(AB). The magnitude is corrected for Galactic extinction \citep{Schlafly_2011}, and the light curve is plotted. For SED modeling, we summed up all the observations for the particular time period using \texttt{UVOTIMSUM} and extracted the magnitude using \texttt{UVOTSOURCE}. Magnitude is corrected using the same procedure as above and then converted the corrected magnitude to corrected flux using the zero point \citep{Breeveld_2011} and conversion factor \citep{10.1093/mnras/stw1516}. 

\subsection{ASAS-SN}
We have also looked for our source in the optical archive and found that a good amount of data is available in ASAS-SN \footnote{\url{http://asas-sn.ifa.hawaii.edu/skypatrol/}} \citep{hart2023asassnskypatrolv20}. We have collected those data points in the g-band and plotted them along with other bands. 

\subsection{Archival SED Data}
We have downloaded the archival SED data from the SSDC SED builder\footnote{\url{https://tools.ssdc.asi.it/SED/}} and used it as the background in all the SED modelling for guidance. It helped to put constraints on our total SEDs.

\section{RESULTS}

\subsection{Multi-wavelength light curves}

\begin{figure*}[htbp]
    \centering
    \includegraphics[width=1.0\textwidth]{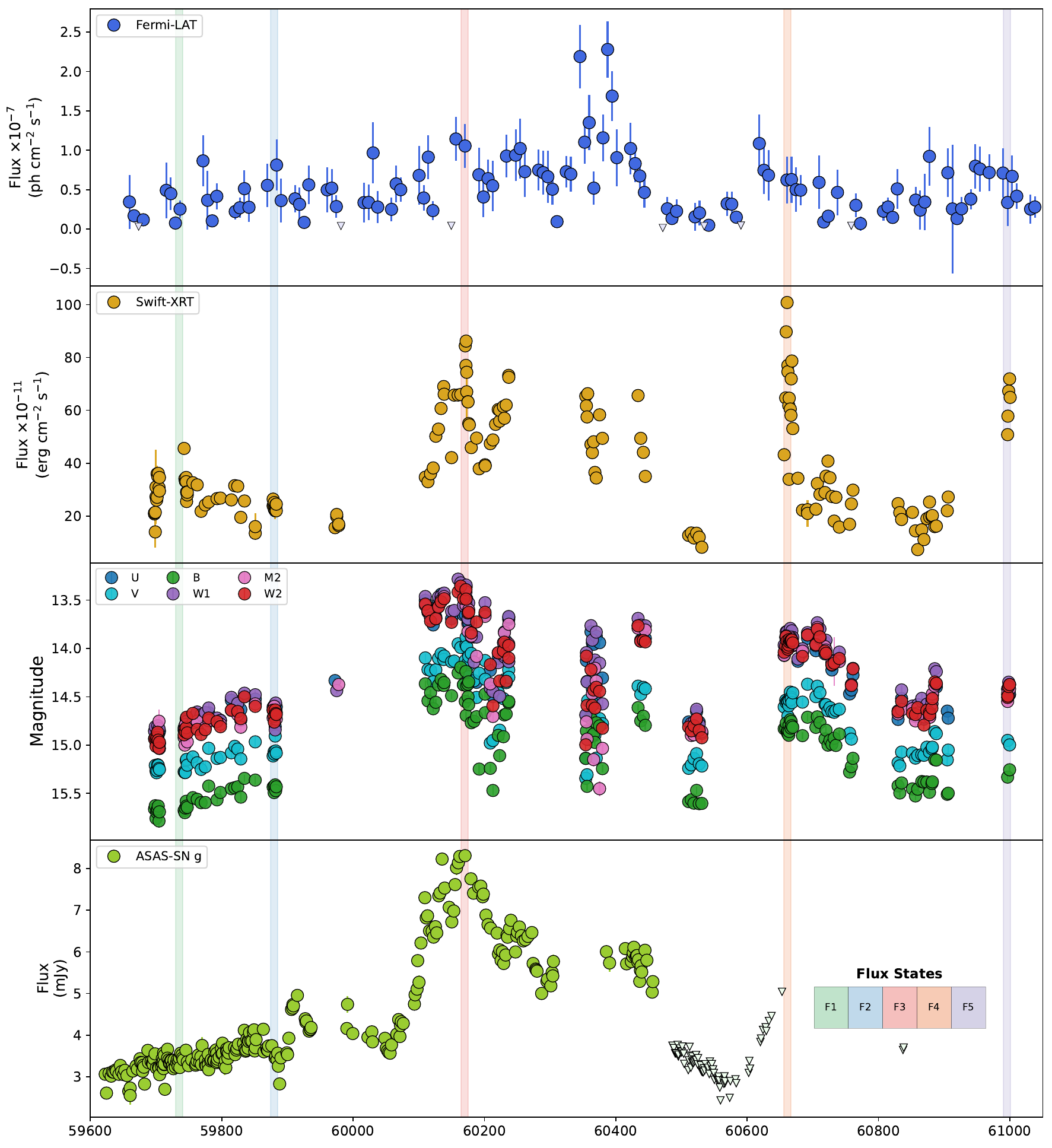}
    \caption{Multi-wavelength Light curve of 1ES 1959+650 from MJD 59600--61041. The marked time intervals are the IXPE observational period represented by various flux states F1--F5. The empty triangles in the lower panel are upper limits.}
    \label{fig:multiwavelength}
\end{figure*}

Figure \ref{fig:multiwavelength} shows the multi-wavelength light curve of 1ES 1959+650 from MJD 59600--61041. Panel 1 shows the 1-day binned gamma-ray light curve. The second panel shows the XRT light curve for energy 0.3--10 keV. In panel 3, we show the UVOT light curve. The archival optical light curves from ASAS-SN (g-band) are shown in panel 4. These light curves reveal pronounced variability across all observed energy bands. We have also marked various time periods with different patches of color. The states are labeled as F1, F2, F3, F4, and F5. These states represent the time period within which the IXPE observation took place. F1 spans from MJD 59730 to 59741, which includes the IXPE observation of June 9, 2022. F2 is taken from MJD 59874--59885, which includes the IXPE observation of October 28, 2022. similarly, F3, F4, F5 is taken from MJD 60164--60175, MJD 60656--60667, MJD 60990--61001 respectively. These states F3, F4, and F5 involve the IXPE observation periods of August 14, 2023, December 18, 2024, and November 13, 2025, respectively. 

\subsection{Polarization results}

\begin{figure*}[htbp]
\centering


\begin{minipage}{0.44\textwidth}
    \centering

    \includegraphics[width=\linewidth]{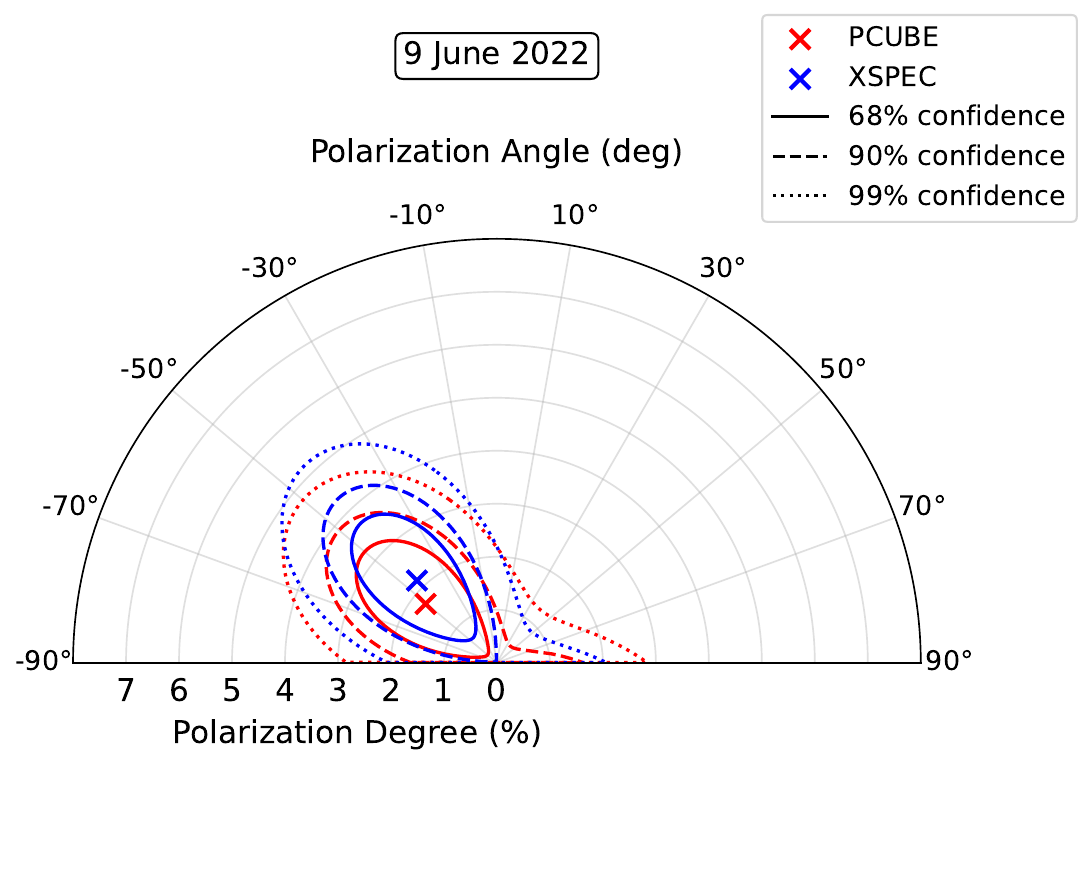}
    \vspace{-0.8cm}
    \subcaption{}
    \captionsetup[subfigure]{skip=2pt}
\end{minipage}
\hfill
\begin{minipage}{0.42\textwidth}
    \centering
    \includegraphics[width=\linewidth]{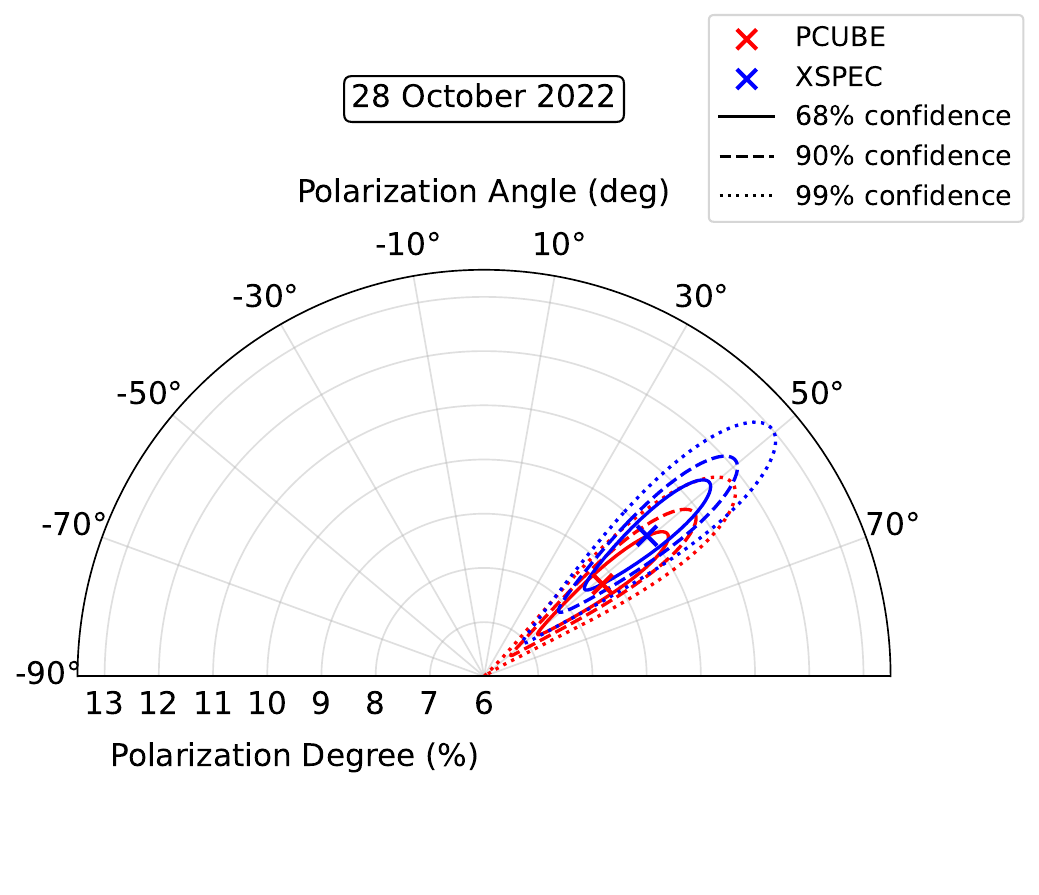}
    \subcaption{}
    \captionsetup[subfigure]{skip=2pt}
\end{minipage}

\vspace{0.1cm}


\begin{minipage}{0.46\textwidth}
    \centering
    \includegraphics[width=\linewidth]{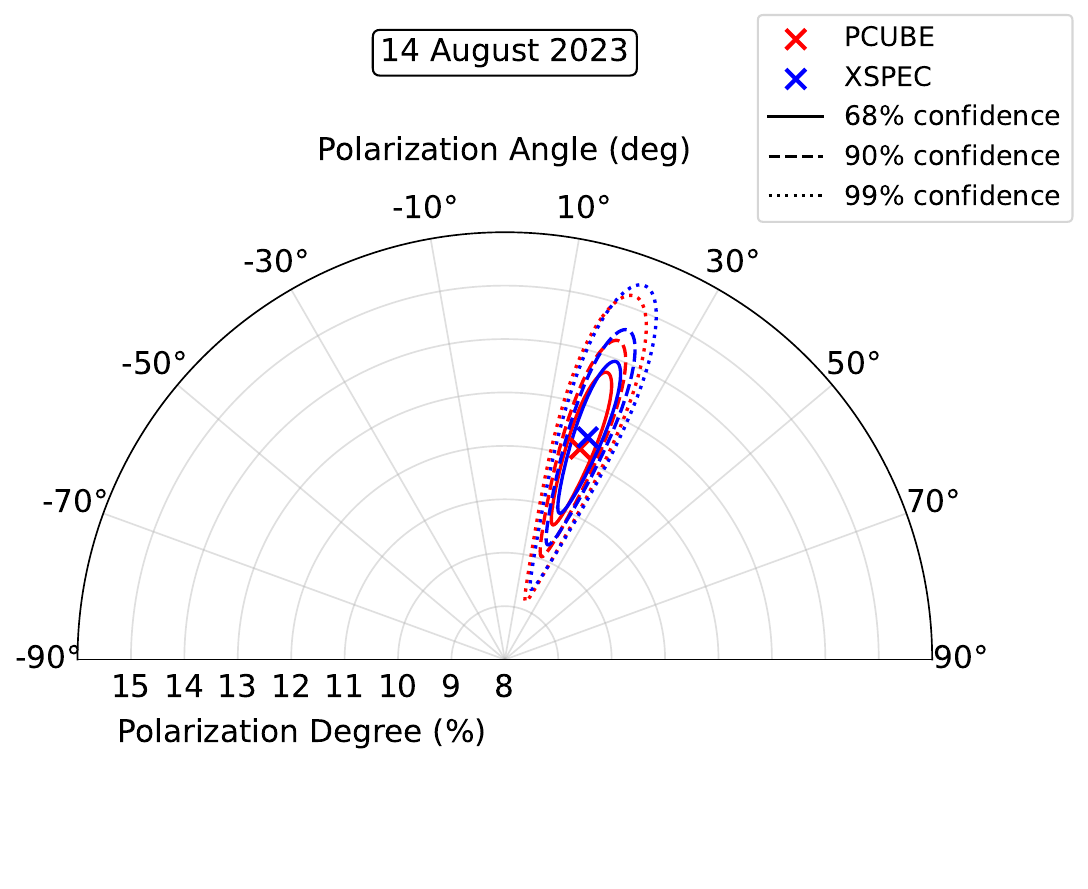}
    \subcaption{}
    \captionsetup[subfigure]{skip=2pt}
\end{minipage}
\hfill
\begin{minipage}{0.42\textwidth}
    \centering
    \includegraphics[width=\linewidth]{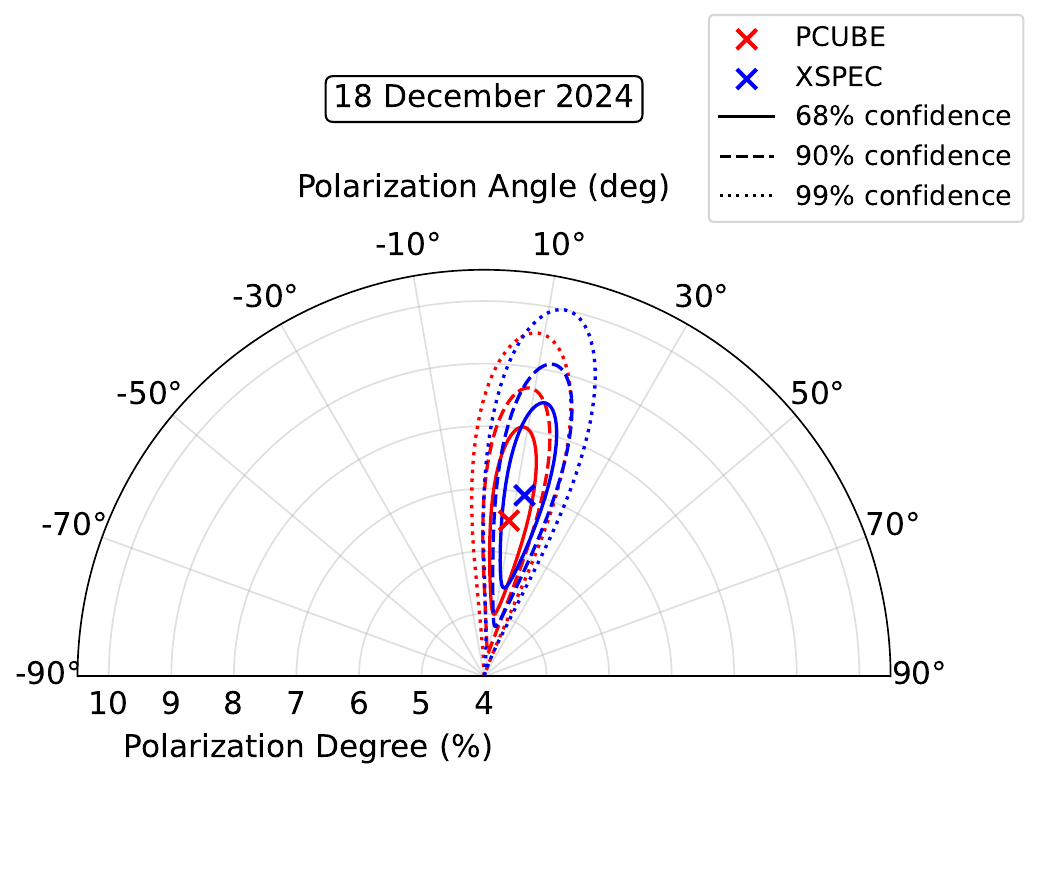}
    \subcaption{}
    \captionsetup[subfigure]{skip=2pt}
\end{minipage}

\vspace{0.1cm}


\begin{minipage}{0.40\textwidth}
    \centering
    \includegraphics[width=\linewidth]{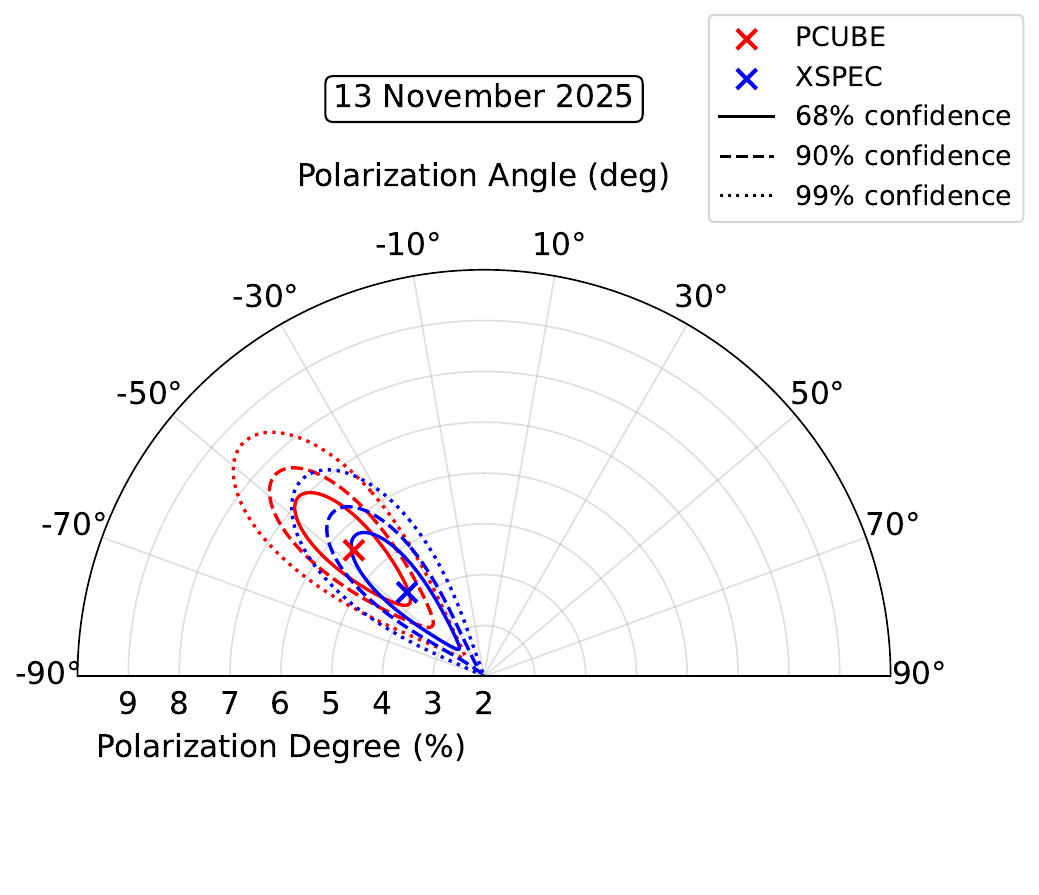}
    \subcaption{}
    \captionsetup[subfigure]{skip=2pt}
\end{minipage}

\caption{\protect\centering 
          All the polar plots show measured polarization in the 2-8 keV band in the polarization degree ($\Pi_X$) and polarization angle ($\Psi_X$) plane, as determined by both PCUBE (red) and XSPEC (blue) analysis. Additionally, the plot displays 68\%, 90\%, and 99\% confidence contours for $\Pi_X$ and $\Psi_X$.
          }

\label{fig:contourplots}

\end{figure*}

We initially analyzed the polarimetric signal from 1ES 1959+650 from June, 2022 to November, 2025 using the \texttt{PCUBE} algorithm. We generated the polarization cubes for the three detector units. These provided us with various polarimetric parameters given in Table \ref{tab:table1}. We initially generated the three polarization cubes for all three detectors over the entire 2-8 keV energy band. Then we generated the polarization cubes in 2-3 keV, 3-4 keV, 4-5 keV, 5-6 keV, 6-7 keV, and 7-8 keV energy bands separately as shown in Table \ref{tab:table2}. The polarization degree ($\Pi_{\rm X}$), polarization angle ($\Psi_{\rm X}$), and minimum detectable polarization (MDP$_{99}$) obtained from PCUBE, along with their 1 sigma error for all the energy bands, are given in Table \ref{tab:table2}. From Table \ref{tab:table1}, it is evident that out of all the epochs observed, the X-ray polarization is found to be significant (above MDP) in the 2nd, 3rd, and 4th observations. 
The least polarization was observed on June 9, 2022, when the source was in low-emission states in both the X-ray and $\gamma$-ray bands. 
After four months, IXPE again observed the source when polarization significantly increased from $1.74\%$ to $8.77\%$. During that period of time, the X-ray flux was significantly lower while the $\gamma$-ray flux was significantly higher. Then, observations took place on August 14, 2023. Out of the five epochs we observed, the maximum amount of polarization ($12.19\%$) was found during this time period, in which the X-ray flux was higher, which means the source is in a high emission state in the X-ray band while in an intermediate emission state in the $\gamma$-ray band. Later on, the source was detected on December 18, 2024, when the source was in an intermediate emission state in the $\gamma$-ray band but in a higher emission state in the X-ray band. A similar case is observed for the observation on November 13, 2025. It can be observed from Table \ref{tab:table1} that there is a significant change in the polarization angle during each of the observations. We have also plotted the protractor plot for each of the observations, which is shown in Figure \ref{fig:contourplots}.

\begin{figure*}[htbp]
\centering

\begin{minipage}[t]{0.48\textwidth}
    \vspace{0pt}
    \centering
    \includegraphics[width=\linewidth]{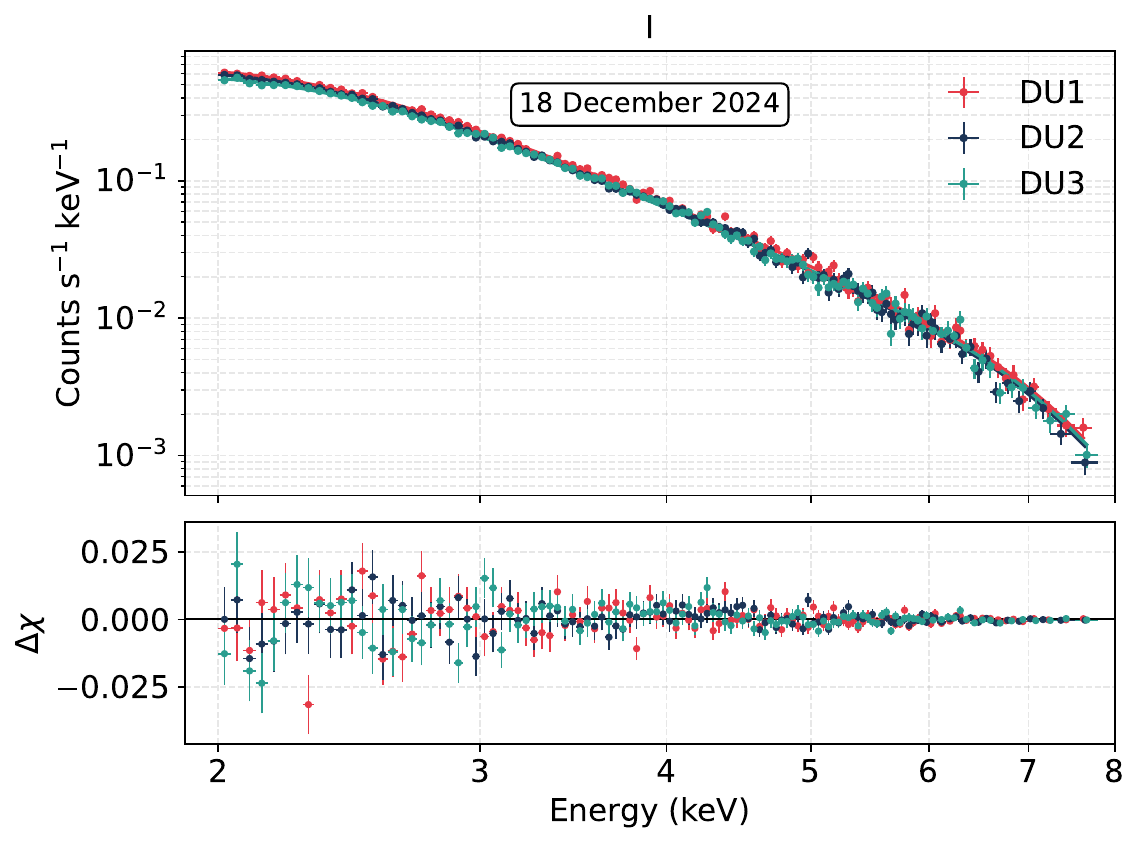}
\end{minipage}
\hfill
\begin{minipage}[t]{0.48\textwidth}
    \vspace{0pt}
    \centering
    \includegraphics[width=\linewidth]{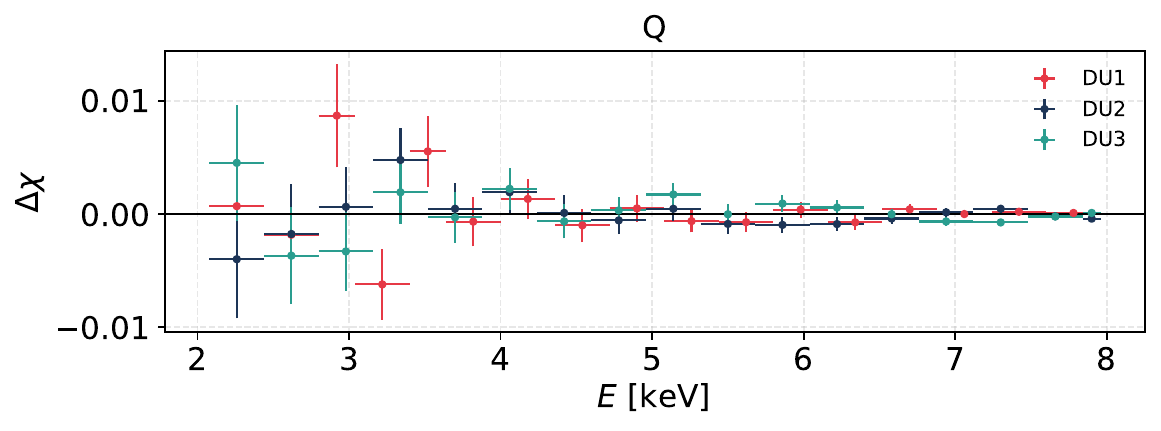}

    \vspace{0.15cm}

    \includegraphics[width=\linewidth]{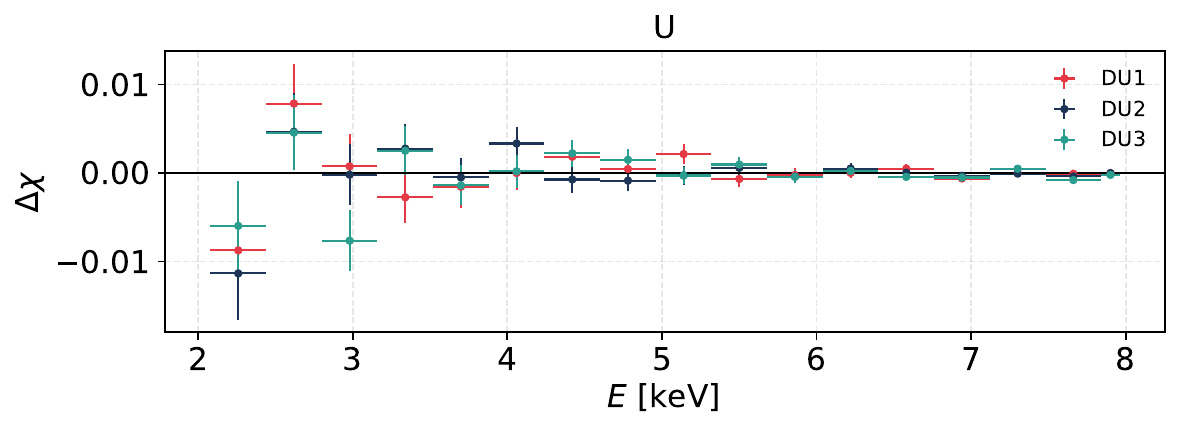}
\end{minipage}
\par\vspace{0.2cm}\textbf{(d)}

\begin{minipage}[t]{0.48\textwidth}
    \vspace{0pt}
    \centering
    \includegraphics[width=\linewidth]{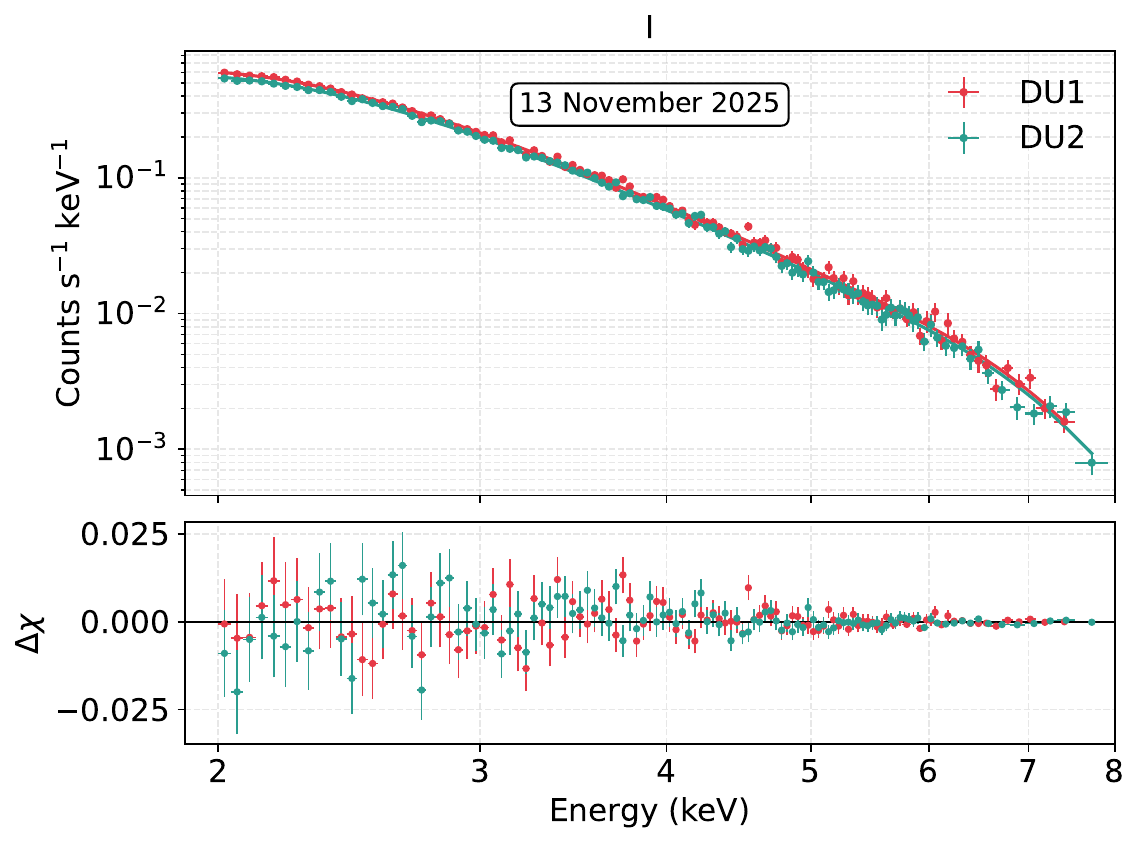}
\end{minipage}
\hfill
\begin{minipage}[t]{0.48\textwidth}
    \vspace{0pt}
    \centering
    \includegraphics[width=\linewidth]{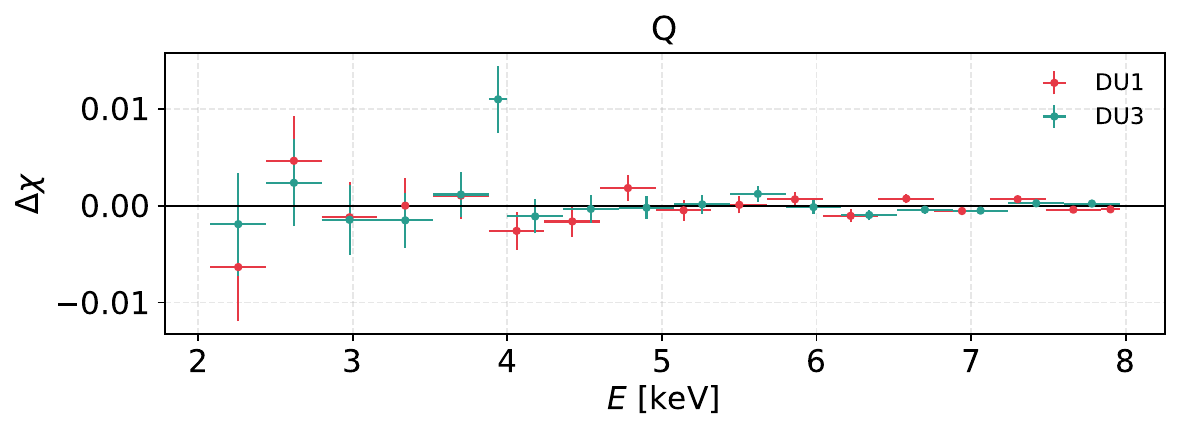}

    \vspace{0.15cm}

    \includegraphics[width=\linewidth]{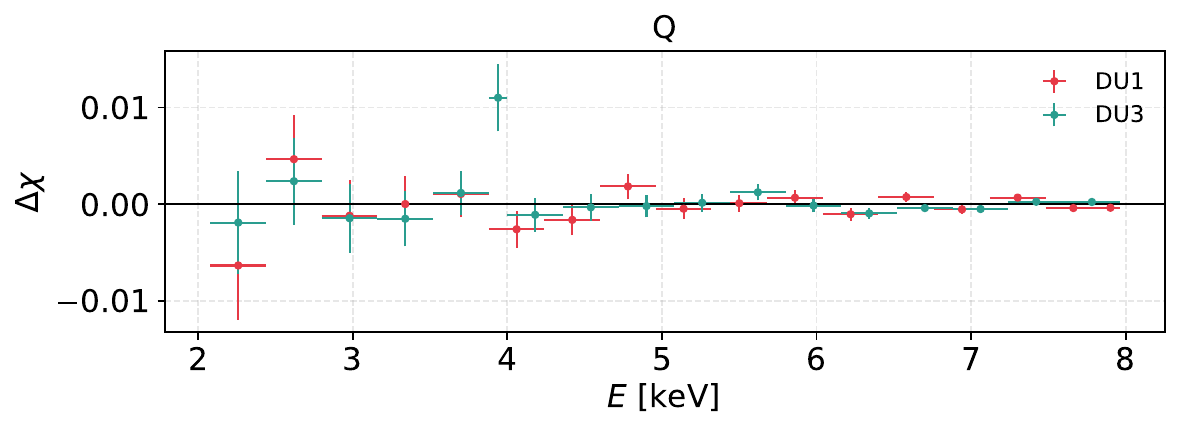}
    
\end{minipage}
\par\vspace{0.2cm}\textbf{(e)}
\caption{Spectropolarimetric fits of I, Q and U spectra corresponding to IXPE observations between 2022-2025. For each observation, the upper panel on the left side shows I spectra, and the lower panel on the left side shows the residue of I spectra, whereas the panel on the right side shows residues of Q and U spectra.}
\label{fig:spectra_and_residue}
\vspace{0.3cm}

\end{figure*}

\begin{figure}[ht!]
    \centering
    \includegraphics[width=0.45\textwidth]{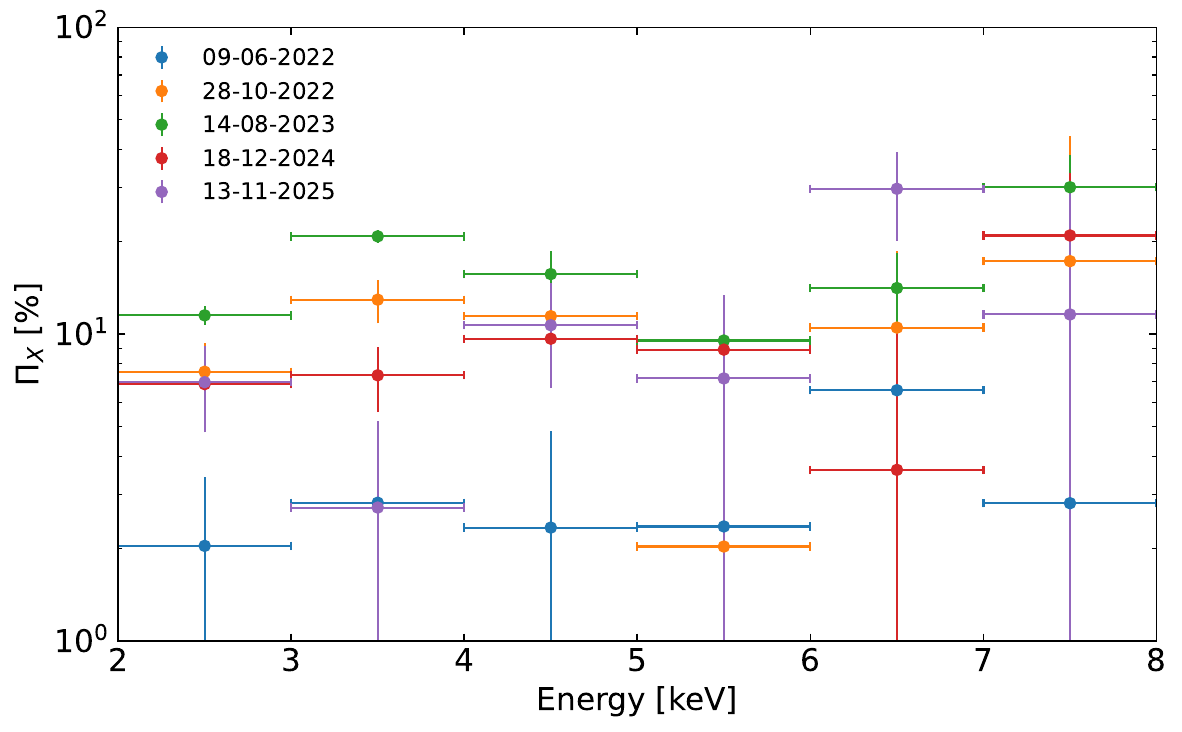}
    \caption{The plot shows polarization degree as a function of energy for different energy bins. Here, different colored points show observations corresponding to different observation dates.}
    \label{fig:polarization_energy}
\end{figure}

We then performed the spectro-polarimetric analysis of the data acquired. For the spectropolarimetric study, the I, Q, and U spectra were extracted for each of the three DUs. We then undertook the spectral fitting of I, Q, and U spectra in the 2-8 keV energy band using \texttt{XSPEC}. The best-fit I spectra along with their residuals and the residuals of Q and U spectra are plotted in Figure \ref{fig:spectra_and_residue}. Comparison between the polarization parameters obtained from PCUBE (model-independent) and the spectro-polarimetric (model-dependent) approach is given in Table \ref{tab:table1}. We also examine the energy-dependent X-ray polarization for all those observations. For that, we have divided the total energy 2-8 keV into various subdivisions: 2-3 keV, 3-4 keV, 4-5 keV, 5-6 keV, 6-7 keV, and 7-8 keV. In all cases, the degree of polarization, along with the polarization angle and MDP, is estimated (see Table \ref{tab:table2}). The distribution of the degree of polarization in terms of energy is shown in Figure~\ref{fig:polarization_energy}. We noticed that the degree of polarization changes with respect to energy, and in most observations, the polarization is higher in the 3--4 and 7--8 keV energy ranges. The similar higher polarization trend in the 3--4 keV energy band is also seen in another HBL object, PKS 2155-304 \citep{2024ApJ...963L..41H}.
However, the polarization in the 7--8 keV band is only significant (above MDP) in the observations done on August 14, 2023. 

The polarization measured in the entire energy band 2--8 keV also changes with time and different flux states (gamma-ray and X-ray). Our interest also lies in finding the correlation between the degree of polarization and various jet parameters that might be responsible for these changes in the polarization. For that, we produced the broadband spectral energy distribution of these epochs when IXPE observations were taken and performed the leptonic modeling to investigate the parameter dependence. The details are given in the next section.

\begin{table*}[ht!]
\centering
\caption{Polarization parameters obtained from model-independent and spectro-polarimetric analysis along with the minimum detectable polarization.
\label{tab:table1}}
\renewcommand{\arraystretch}{1.2}

\begin{tabular}{cccccccl}
\toprule

\textbf{OBSID} &
\textbf{Date} &
\multicolumn{2}{c}{\textbf{Model Independent}} &
\multicolumn{3}{c}{\textbf{Spectro-polarimetry}} & {\bf MDP} (\%) \\

\cmidrule(lr){3-4}
\cmidrule(lr){5-7}

&
&
$\Pi_X$ (\%) &
$\psi_X$ ($^\circ$) &
$\Pi_X$ (\%) &
$\psi_X$ ($^\circ$) &
$\chi^2/dof$ &\\

\midrule

01006001 &
09-06-2022 &
$1.74 \pm 1.06$ &
$-50.49 \pm 17.49$ &
$2.16 \pm 1.59$ &
$-44.20 \pm 23.78$ &
1.10 & 3.47 \\

02004801 &
28-10-2022 &
$8.77 \pm 1.46$ &
$52.13 \pm 4.77$ &
$9.97 \pm 2.11$ &
$49.22 \pm 6.12$ &
1.11 & 4.43\\

02250801 &
14-08-2023 &
$12.19 \pm 0.66$ &
$19.61 \pm 1.54$ &
$12.44 \pm 0.96$ &
$20.47 \pm 2.22$ &
1.37 & 1.99 \\

03250801 &
18-12-2024 &
$6.52 \pm 1.24$ &
$9.07 \pm 5.43$ &
$6.96 \pm 0.02$ &
$12.61 \pm 7.20$ &
1.10  & 3.75 \\

04004201 &
13-11-2025 &
$5.56 \pm 1.53$ &
$-44.31 \pm 8.23$ &
$4.24 \pm 1.41$ &
$-42.51 \pm 16.61$ &
0.99  & 5.46 \\

\bottomrule
\end{tabular}

\end{table*}

\begin{table*}
\centering
\caption{Energy-dependent polarization parameters for five different epochs.}
\label{tab:table2}
\renewcommand{\arraystretch}{1.3}
\setlength{\tabcolsep}{4pt}

\resizebox{\textwidth}{!}{%
\begin{tabular}{cccccccc}
\hline
\hline

Date & Polarization Parameters & 2--3 keV & 3--4 keV & 4--5 keV & 5--6 keV & 6--7 keV & 7--8 keV \\
\hline

\multirow{3}{*}{09-06-2022}
& $\psi_{\rm X}$ (deg) & $-38.9 \pm 19.42$ & $-79.77 \pm 16.2$ & $-53.12 \pm 30.77$ & $16.7 \pm 46.67$ & $-25.48 \pm 25.67$ & $56.60 \pm 113.30$ \\
& $\Pi_{\rm X}$ (\%)   & $2.04 \pm 1.39$ & $2.82 \pm 1.59$ & $2.34 \pm 2.51$ & $2.36 \pm 3.84$ & $6.56 \pm 5.88$ & $2.81 \pm 10.92$ \\
& MDP$_{99}$ (\%)      & 4.21 & 4.84 & 7.62 & 11.64 & 17.82 & 33.11 \\
\hline

\multirow{3}{*}{28-10-2022}
& $\psi_{\rm X}$ (deg) & $55.27 \pm 6.80$ & $49.59 \pm 4.66$ & $36.01 \pm 8.51$ & $71.6 \pm 5.28$ & $54.91 \pm 22.27$ & $81.97 \pm 27.05$ \\
& $\Pi_{\rm X}$ (\%)   & $7.54 \pm 1.79$ & $12.95 \pm 2.11$ & $11.44 \pm 3.39$ & $2.03 \pm 5.28$ & $10.5 \pm 8.15$ & $17.29 \pm 27.05$ \\
& MDP$_{99}$ (\%)      & 5.43 & 6.39 & 10.29 & 16.03 & 24.74 & 49.44 \\
\hline

\multirow{3}{*}{14-08-2023}
& $\psi_{\rm X}$ (deg) & $20.28 \pm 1.99$ & $18.37 \pm 2.59$ & $20.175 \pm 2.98$ & $25.59 \pm 7.84$ & $14.20 \pm 8.62$ & $15.57 \pm 7.94$ \\
& $\Pi_{\rm X}$ (\%)   & $11.51 \pm 0.8$ & $20.83 \pm 0.98$ & $15.69 \pm 2.98$ & $9.53 \pm 2.61$ & $14.13 \pm 4.25$ & $30.12 \pm 8.29$ \\
& MDP$_{99}$ (\%)      & 2.43 & 2.97 & 4.95 & 7.91 & 12.89 & 25.32 \\
\hline

\multirow{3}{*}{18-12-2024}
& $\psi_{\rm X}$ (deg) & $4.93 \pm 6.43$ & $6.79 \pm 6.91$ & $28.21 \pm 8.12$ & $26.64 \pm 13.5$ & $49.35 \pm 52.07$ & $-36.35 \pm 17.13$ \\
& $\Pi_{\rm X}$ (\%)   & $6.87 \pm 1.54$ & $7.34 \pm 1.77$ & $9.66 \pm 2.74$ & $8.9 \pm 4.19$ & $3.61 \pm 6.57$ & $20.97 \pm 12.5$ \\
& MDP$_{99}$ (\%)      & 4.67 & 5.36 & 8.30 & 12.72 & 19.91 & 38.00 \\
\hline

\multirow{3}{*}{13-11-2025}
& $\psi_{\rm X}$ (deg) & $-47.19 \pm 9.02$ & $-0.64 \pm 26.67$ & $-50.55 \pm 10.79$ & $7.89 \pm 25.02$ & $-55.22 \pm 9.29$ & $-43.98 \pm 44.25$ \\
& $\Pi_{\rm X}$ (\%)   & $6.97 \pm 2.19$ & $2.72 \pm 2.5$ & $10.69 \pm 4.02$ & $7.17 \pm 6.26$ & $29.77 \pm 9.58$ & $11.59 \pm 17.89$ \\
& MDP$_{99}$ (\%)      & 6.65 & 7.69 & 12.21 & 18.97 & 29.22 & 54.20 \\
\hline

\end{tabular}
}
\end{table*}



\begin{figure*}[htbp]
\centering


\begin{minipage}[t]{0.48\textwidth}
    \vspace{0pt}
    \centering
    \includegraphics[width=\linewidth]{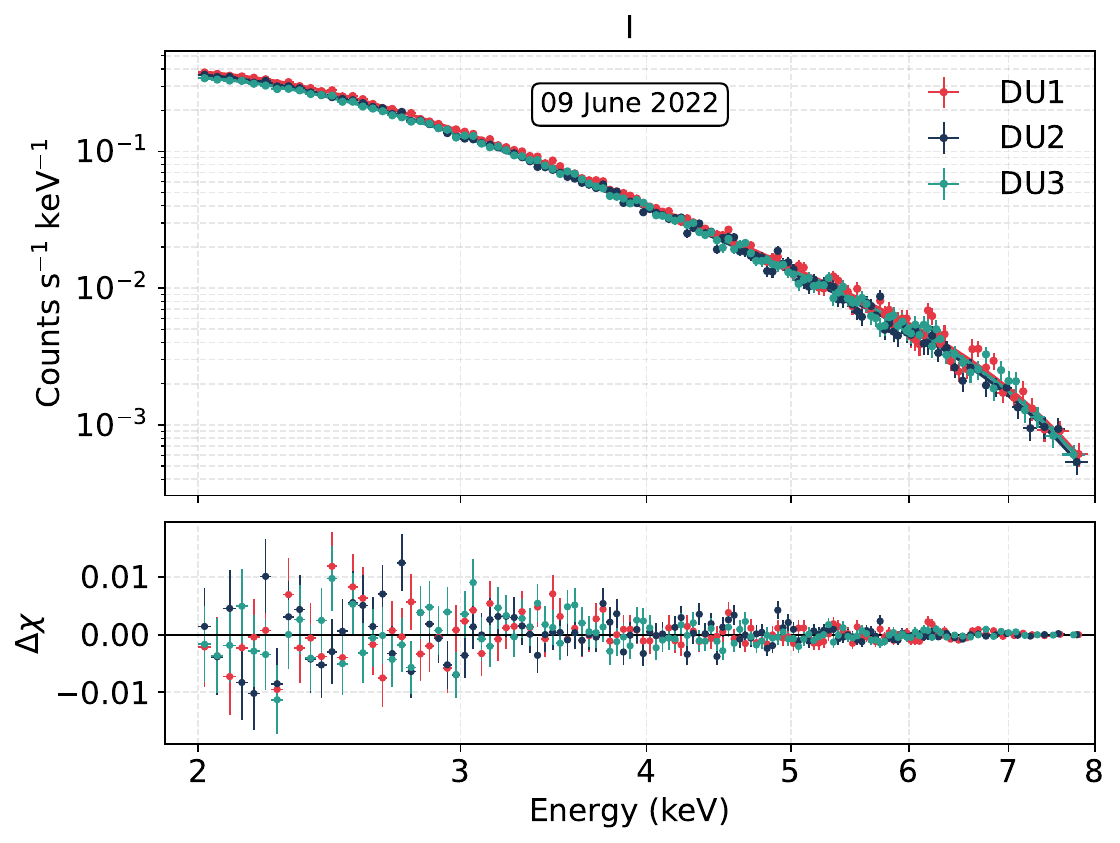}
\end{minipage}
\hfill
\begin{minipage}[t]{0.48\textwidth}
    \vspace{0pt}
    \centering
    \includegraphics[width=\linewidth]{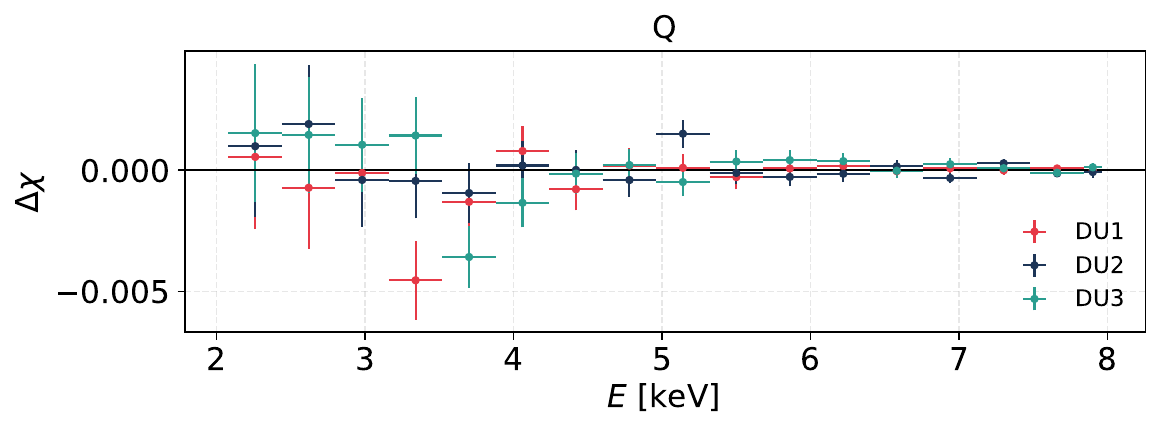}

    \vspace{0.15cm}

    \includegraphics[width=\linewidth]{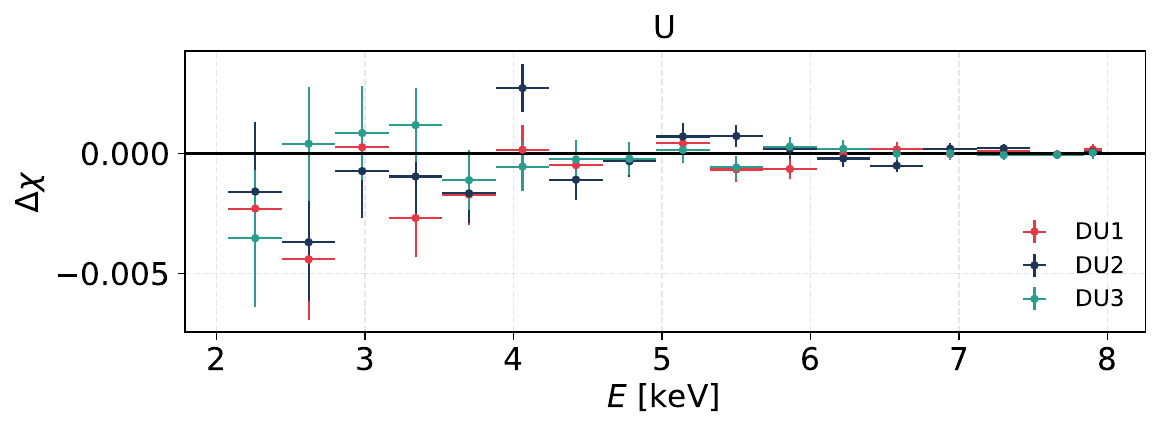}
\end{minipage}
\par\vspace{0.2cm}\textbf{(a)}

\vspace{0.4cm}

\begin{minipage}[t]{0.48\textwidth}
    \vspace{0pt}
    \centering
    \includegraphics[width=\linewidth]{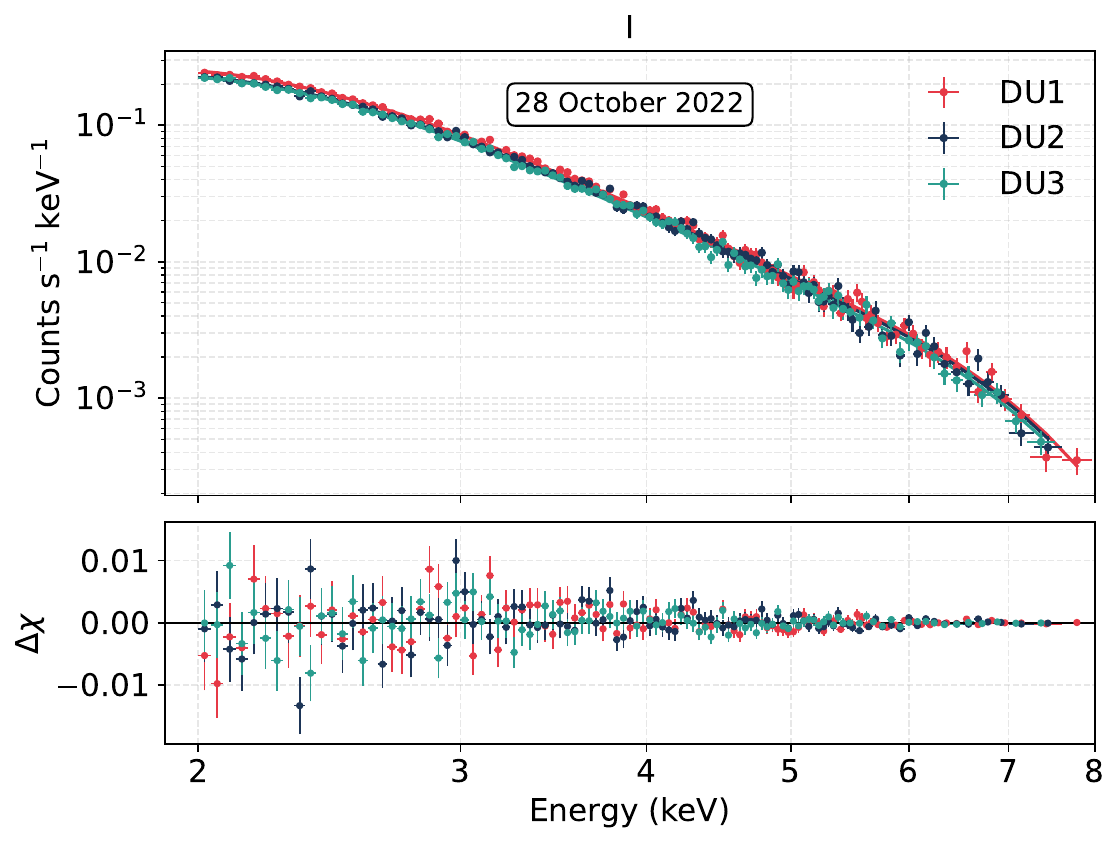}
\end{minipage}
\hfill
\begin{minipage}[t]{0.48\textwidth}
    \vspace{0pt}
    \centering
    \includegraphics[width=\linewidth]{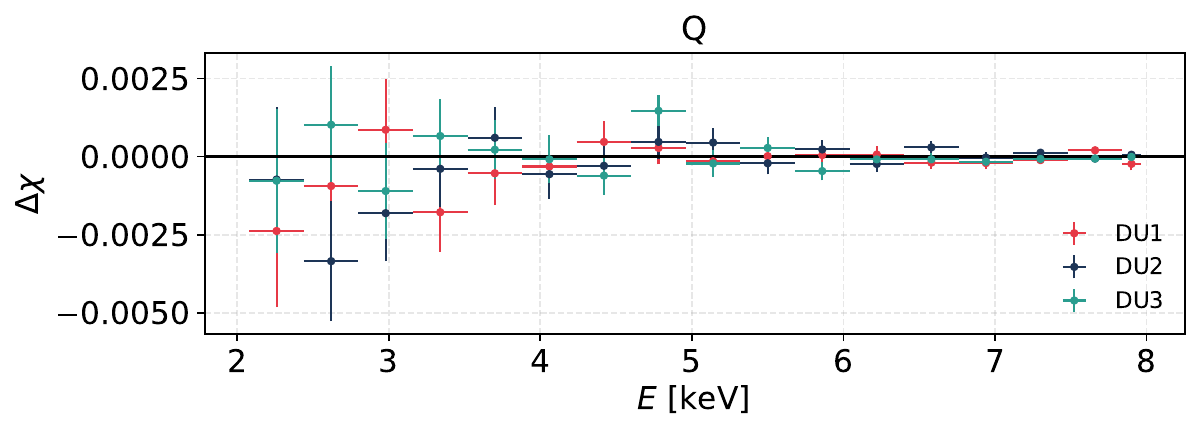}

    \vspace{0.15cm}

    \includegraphics[width=\linewidth]{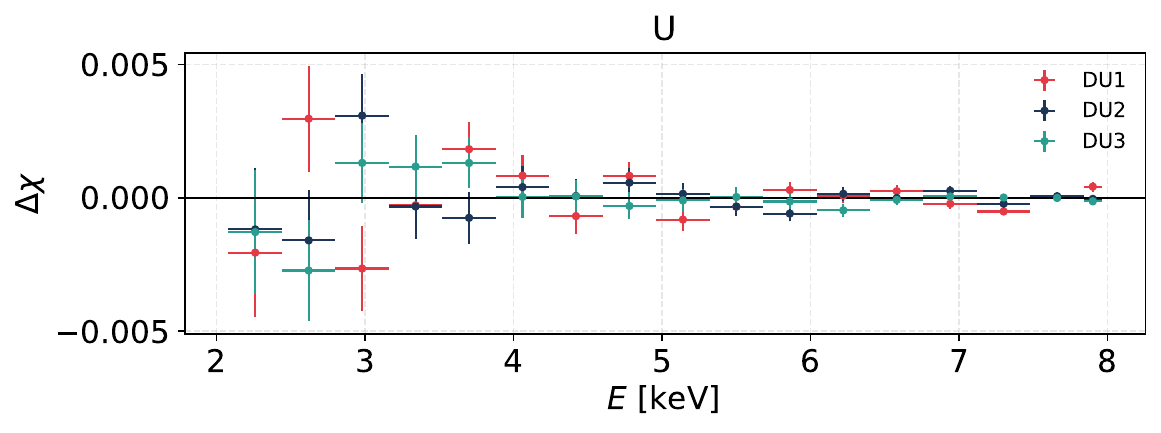}
\end{minipage}
\par\vspace{0.2cm}\textbf{(b)}

\begin{minipage}[t]{0.48\textwidth}
    \vspace{0pt}
    \centering
    \includegraphics[width=\linewidth]{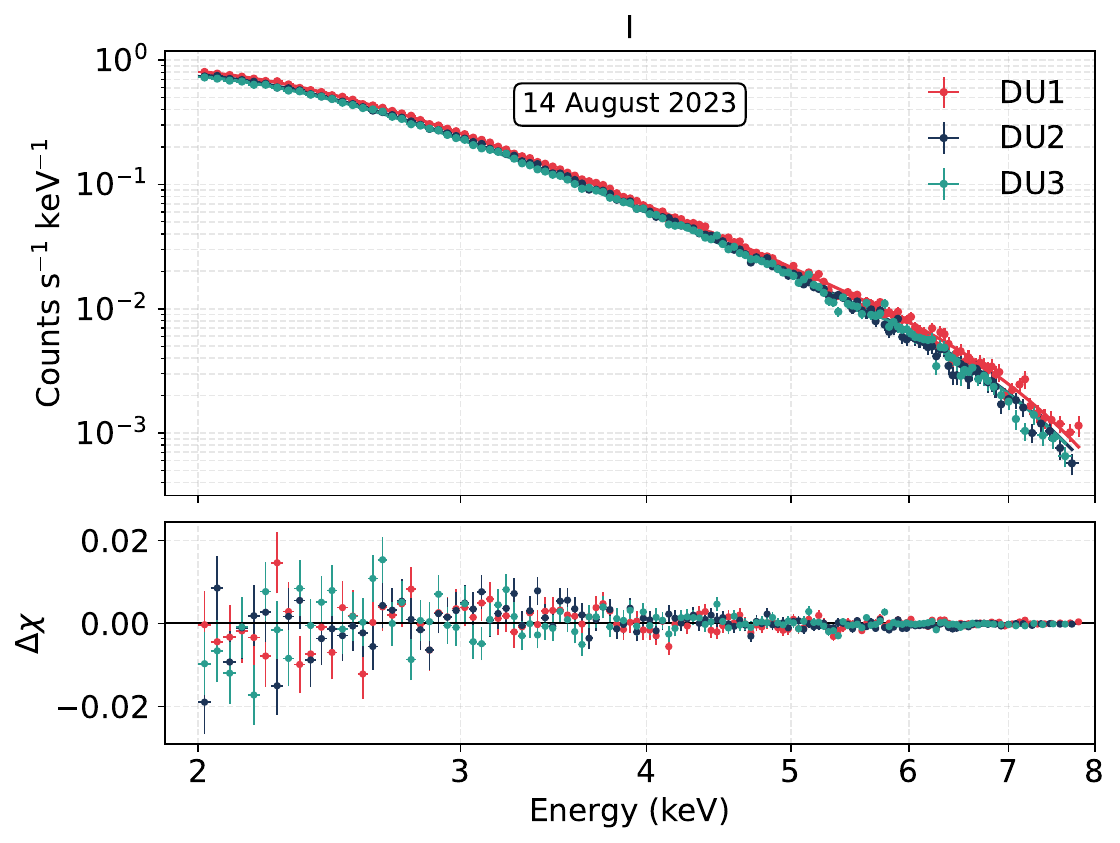}
\end{minipage}
\hfill
\begin{minipage}[t]{0.48\textwidth}
    \vspace{0pt}
    \centering
    \includegraphics[width=\linewidth]{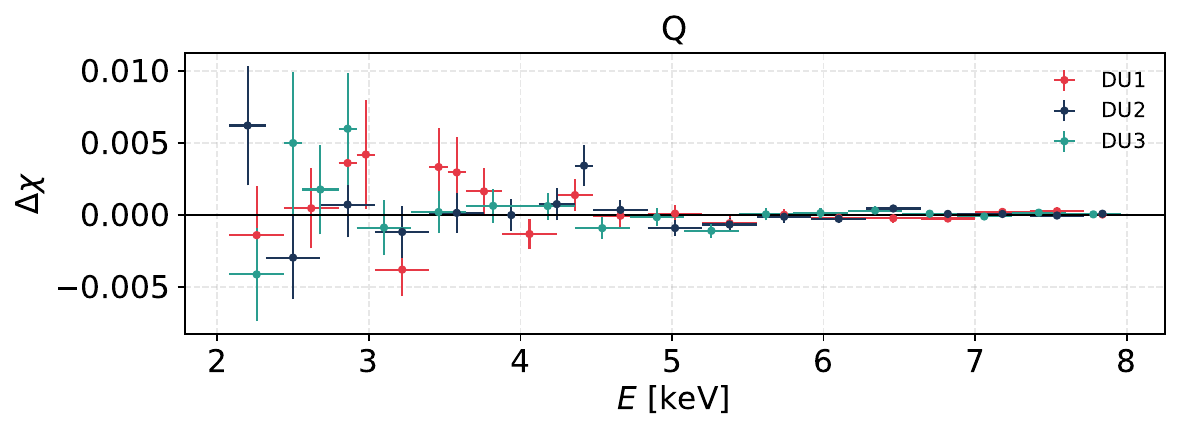}

    \vspace{0.15cm}

    \includegraphics[width=\linewidth]{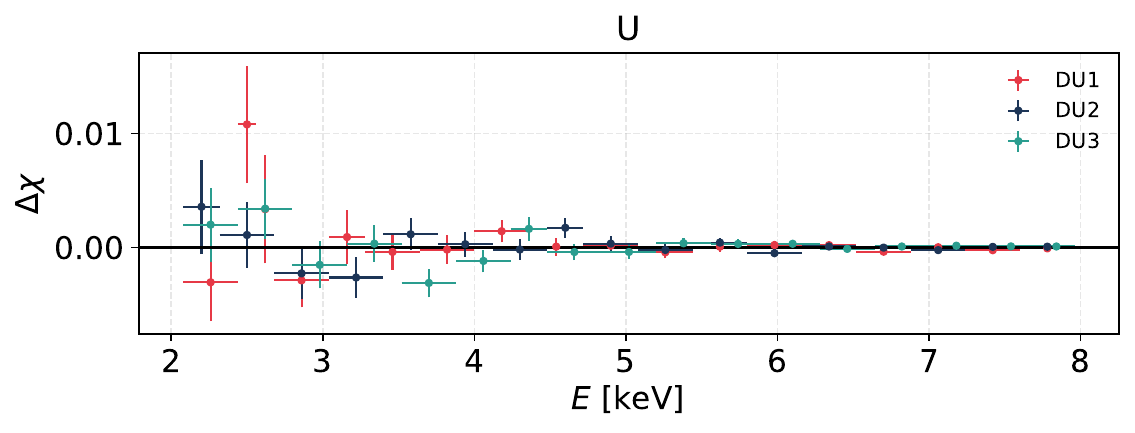}
\end{minipage}
\par\vspace{0.2cm}\textbf{(c)}
\end{figure*}

\vspace{-0.03cm}   

\subsection{Spectral Energy Distribution (SED)}
A better way to understand the emission mechanism of a blazar is through the modeling of its spectral energy distribution (SED). SED gives information regarding various physical processes happening in the relativistic jets and surrounding areas close to the supermassive black holes. We have compiled the multi-wavelength data from different observatories, such as Fermi-LAT, Swift-XRT, and Swift-UVOT, and after analyzing it, we constructed the broadband SED for five marked states. For SED modeling, we used the publicly available code \texttt{JetSet} \footnote{\url{https://jetset.readthedocs.io/en/1.3.0/}}. JetSet is used to fit the numerical model to the observed data and gives the optimal parameter values that could be helpful for the identification of the emission mechanism. We plotted the SED for all five marked states corresponding to all IXPE observations to investigate potential changes in the source’s physical conditions that might give rise to the polarization of X-rays and changes in polarization with time. We used the broken-power law (bkn) model for the electron distribution, where the lower energy spectral slope is represented as $p$, the higher energy spectral slope as $p_1$, and the turnover energy is represented as $\gamma_{\mathrm{break}}$. The model assumes that the emission originates from a spherical region of radius $R$, populated by non-thermal electrons whose energy distribution follows a broken power-law. This distribution is described as follows.
\begin{equation}
N(\gamma)\, d\gamma =
\left\{
\begin{array}{ll}
N_0\, \gamma^{-p}\, d\gamma & \text{for } \gamma_{\text{min}} < \gamma < \gamma_{\text{break}} \\
N_0\, \gamma_{\text{break}}^{p_1 - p}\, \gamma^{-p_1}\, d\gamma & \text{for } \gamma_{\text{break}} < \gamma < \gamma_{\text{max}}
\end{array}
\right.
\label{eq:bkn}
\end{equation}

\begin{figure*}[htbp]
\centering


\begin{minipage}{0.42\textwidth}
    \centering
    \includegraphics[width=\linewidth]{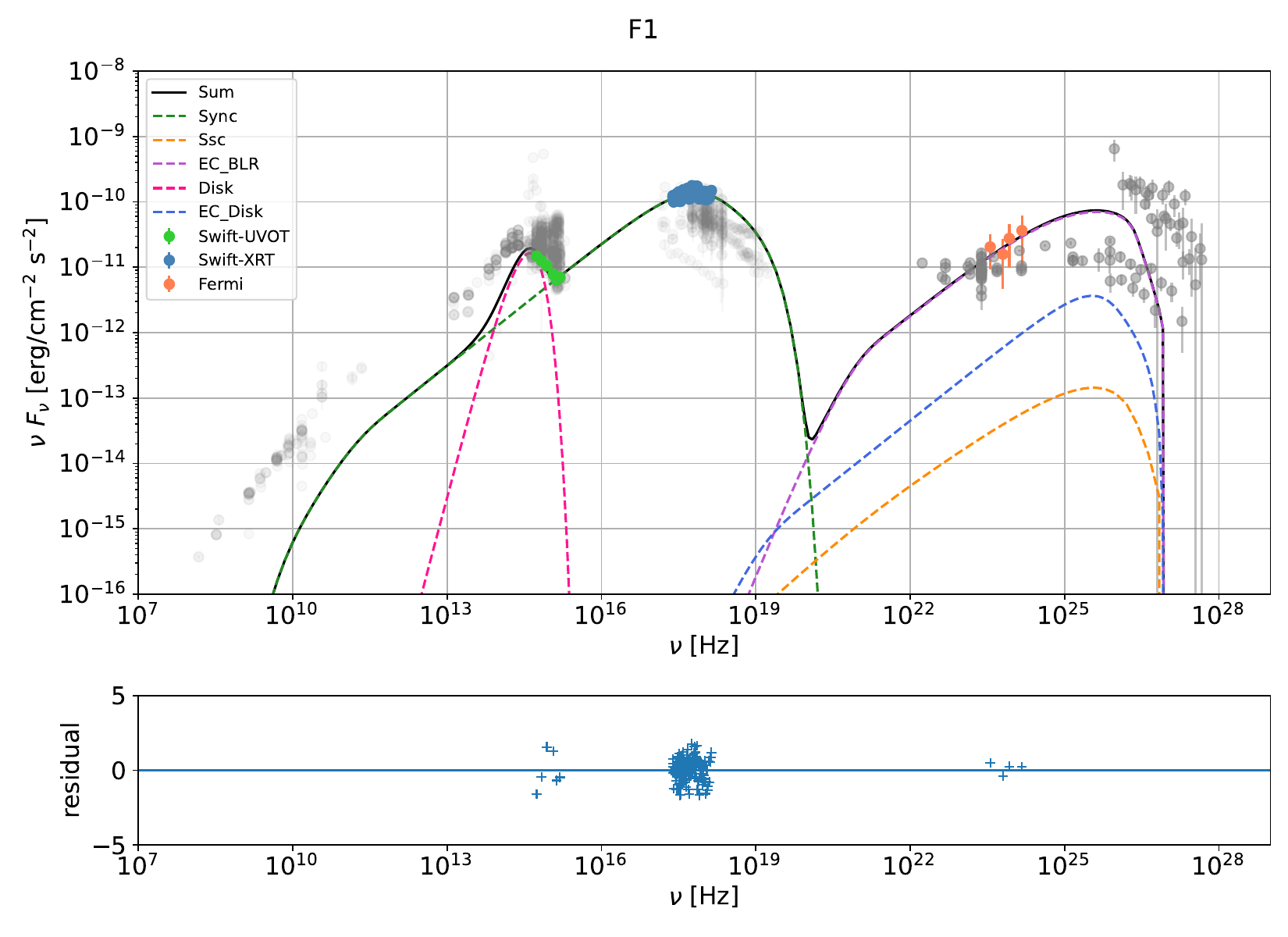}
    \subcaption{}
\end{minipage}
\hfill
\begin{minipage}{0.42\textwidth}
    \centering
    \includegraphics[width=\linewidth]{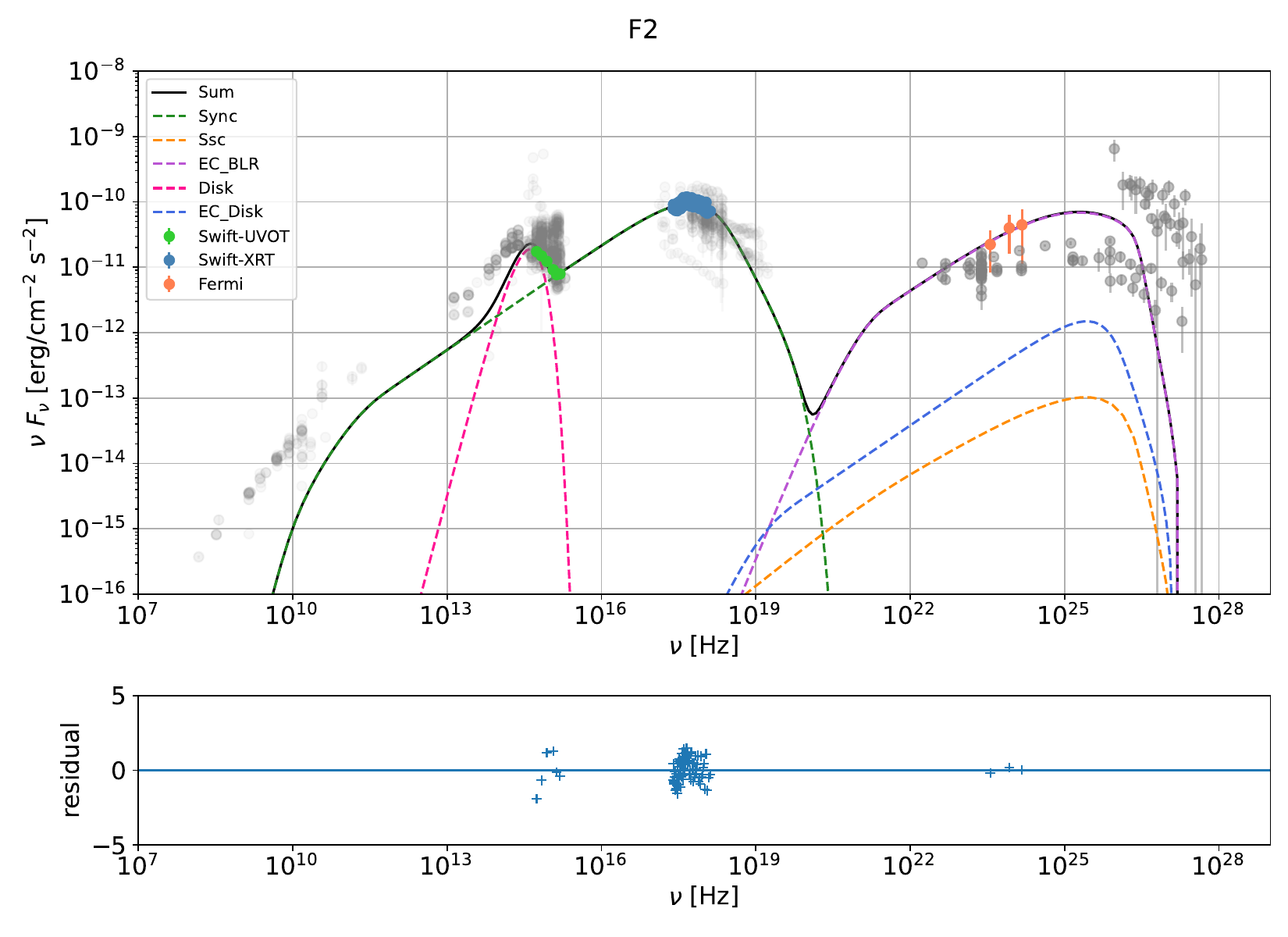}
    \subcaption{}
\end{minipage}

\vspace{0.8cm}


\begin{minipage}{0.42\textwidth}
    \centering
    \includegraphics[width=\linewidth]{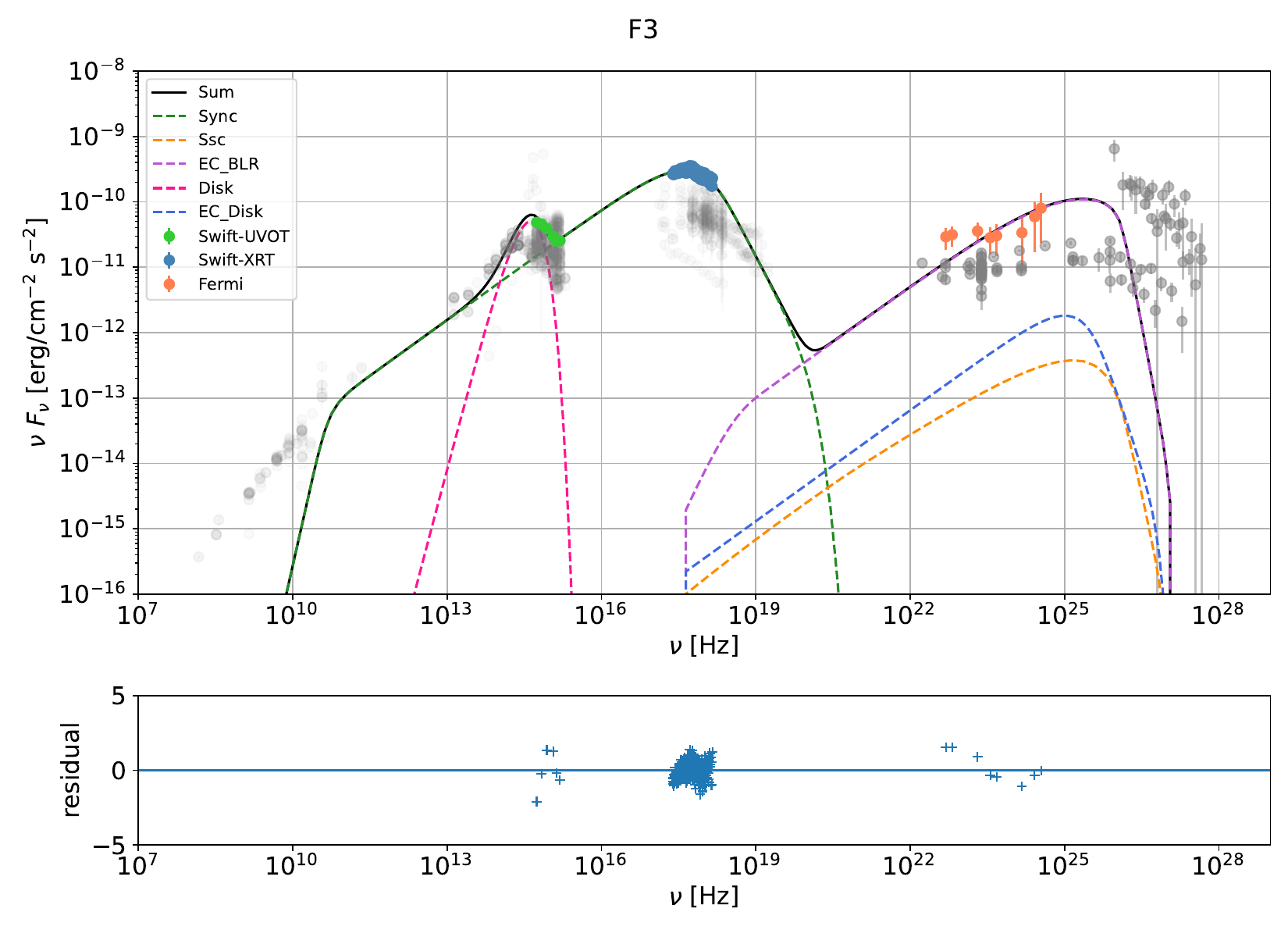}
    \subcaption{}
\end{minipage}
\hfill
\begin{minipage}{0.42\textwidth}
    \centering
    \includegraphics[width=\linewidth]{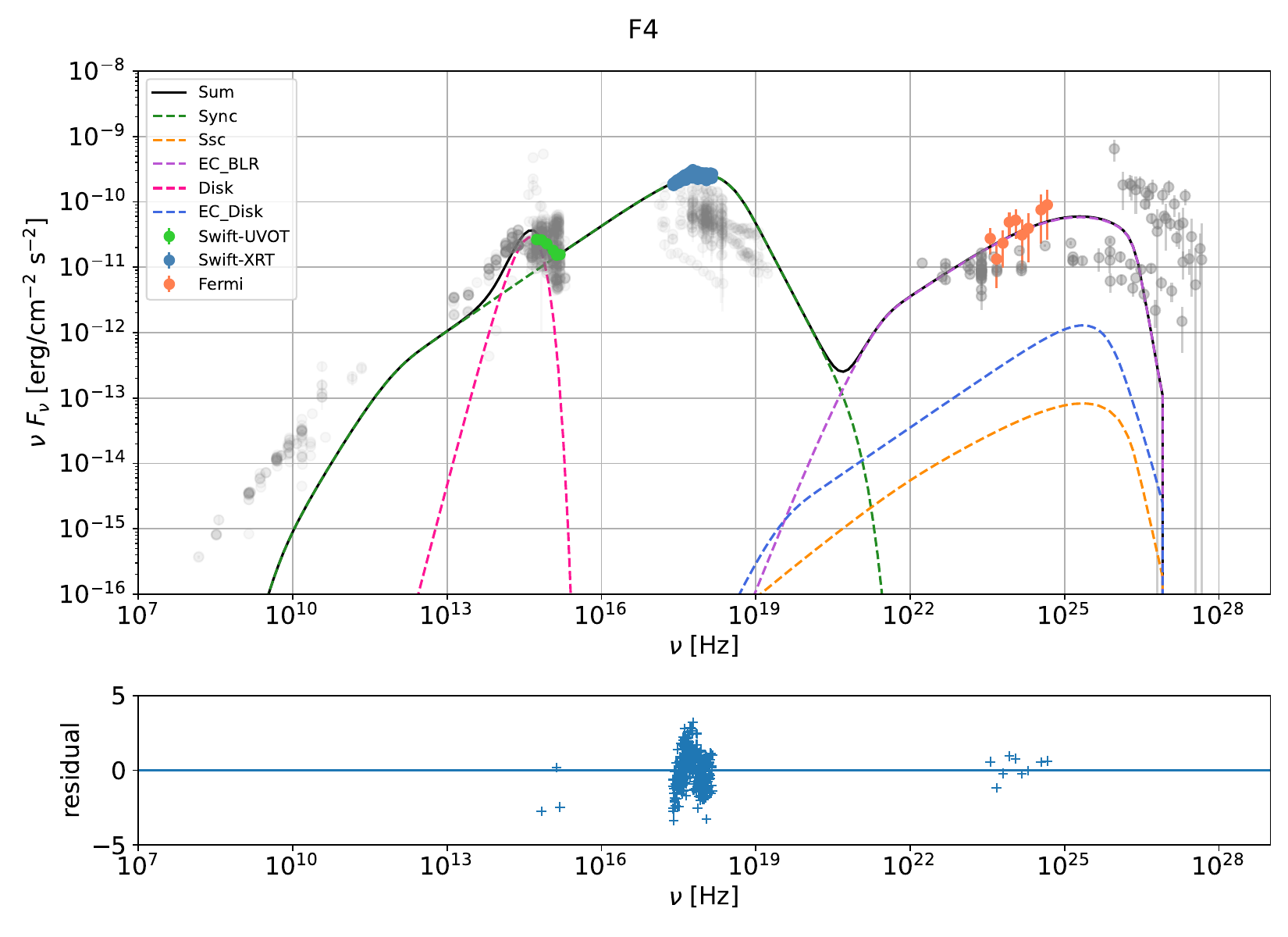}
    \subcaption{}
\end{minipage}

\vspace{0.8cm}


\begin{minipage}{0.42\textwidth}
    \centering
    \includegraphics[width=\linewidth]{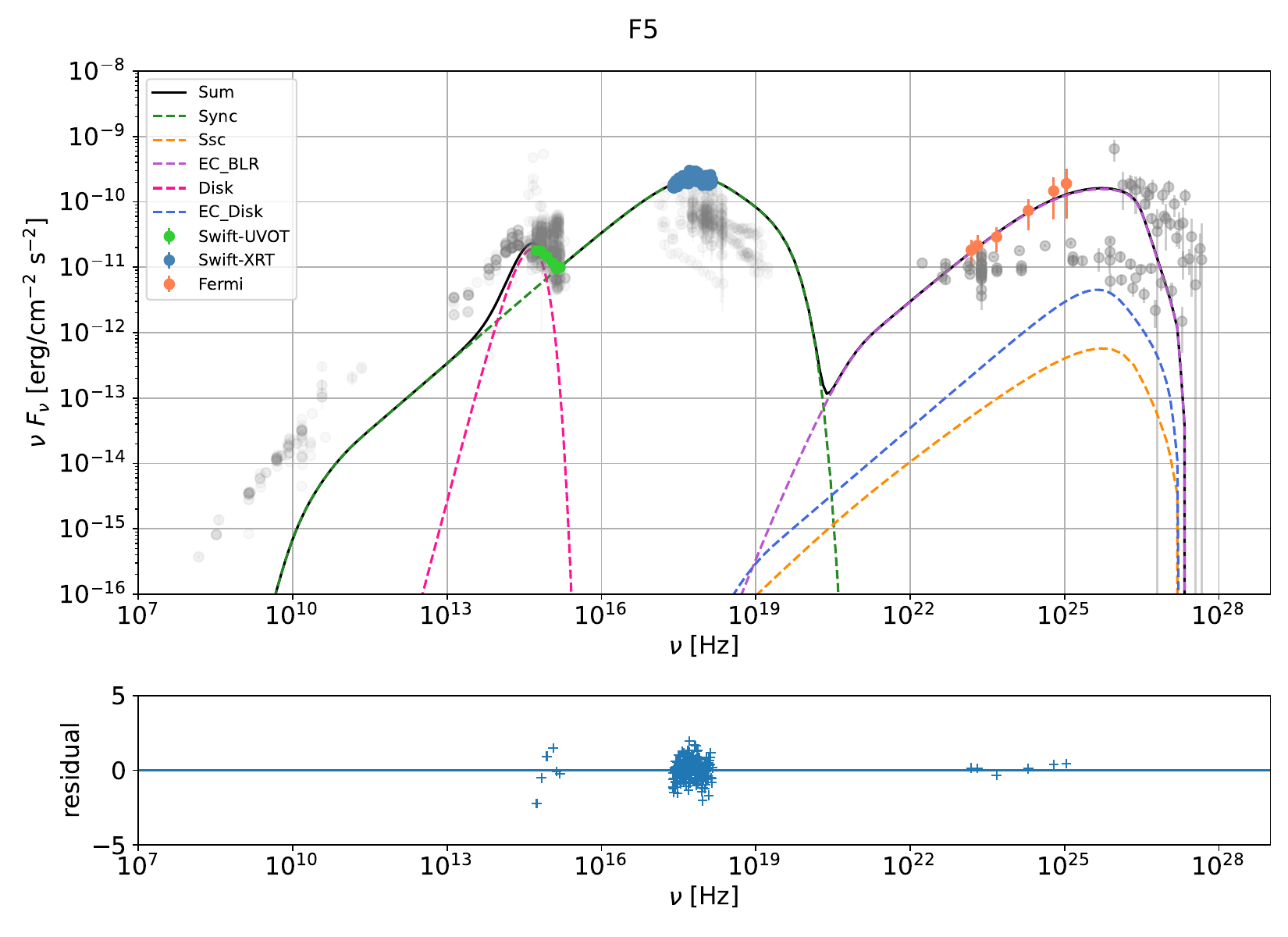}
    \subcaption{}
\end{minipage}

\caption{\protect\centering
The broadband SEDs of the flux states F1 (a), F2 (b), F3 (c), F4 (d), and F5 (e) fitted with a one-zone leptonic model. The data and the various colorful lines are self-explanatory. The grey data points shown in all the upper panels are non-simultaneous archival data points. The lower panel shows the residuals of the best-fit model.}

\label{fig:sed}

\end{figure*}

Using this distribution, JetSeT solves the transport equations to calculate the resulting photon flux from synchrotron and inverse Compton processes. SED modeling typically involves numerous parameters. 
In our modeling, we have considered the contribution of the accretion disk and the BLR in the emission. These two act as the external photon fields that would provide a sufficient number of photons to produce $\gamma$-ray emission. The optical depth of BLR is considered to be 1.0 which is producing most of the gamma-ray photons. We have number of parameters related to the particle distribution, external photons fields and the jet parameters, and it is nearly impossible to optimized for all the parameters to get the best fit. Therefore, to minimize the number of free parameters, we fixed some of the parameters to their standard values, such as inner and outer radii of the BLR, to a standard values ($R_{\mathrm{BLR, in}} = 2 \times 10^\mathrm{17} cm$, $R_{\mathrm{BLR, out}} = 1 \times 10^\mathrm{18} cm$). The variability timescale constrains the size of the emission region to $R < 1.26 \times 10^{16}~\mathrm{cm}$, and its location down the jet is estimated to be $R_H \approx 3.95 \times 10^{17}~\mathrm{cm}$. These $R$ and $R_H$ values were used as the initial guess. The Doppler factor $\delta \approx 10.0$ was given as the initial guess, and we fixed the viewing angle of the jet $\theta$ at $2.0^\circ$. We fixed values for redshift $z$ and $\theta$, while treating $R$, $R_H$, and $L_{\text{disk}}$ as free parameters, which were later compared with observationally constrained values. We took the number of cold protons in the jet that might be contributing to the production of total power in the jet, and the ratio of cold protons to relativistic electrons was considered to be 0.1. We have listed the best-fit parameters for all the states in Table \ref{tab:sed_params}, and the corresponding SEDs with the model fit are given in Figure \ref{fig:sed}. The energy densities of the accretion disk $(U_{\mathrm{Disk}})$, BLR $(U_{\mathrm{BLR}})$, electron $(U_{\mathrm{e}})$ and magnetic field $(U_{\mathrm{B}})$ is also calculated for each state using jetset and listed in Table \ref{tab:sed_params}. As we noticed, the most important parameters turned out to be particle spectral index, magnetic field strength, Doppler factor, and the BLR photon density which can vary significantly to fit the broadband data of different flux state. The total jet luminosity estimated during these flux states is of the order of 10$^{44}$ erg/sec which is much below the total Eddington luminosity of the source (L$_{Edd}$ = 1.38$\times 10^{38} (\frac{M}{M_{\odot}})$ = 1.38$\times 10^{45}$ for M=10$^{7} M_{\odot}$).
As we know, the jet parameters such as the bulk Lorentz factor, magnetic field strength and the particle distribution can play an important role in changing the flux state and hence we examine their dependence on the observed X-ray polarization.

\begin{table*}[htbp]
\centering
\caption{The parameters obtained from modeling the multifrequency SEDs.}
\label{tab:sed_params}

\footnotesize
\renewcommand{\arraystretch}{1.1}
\setlength{\tabcolsep}{4pt}

\resizebox{\textwidth}{!}{
\begin{tabular}{llccccc}
\hline
\hline
Symbol & Parameter (Units) & F1 & F2 & F3 & F4 & F5 \\
\hline

$\gamma_{\min}$ & Low Energy Cut-Off & 47.54 & 43.8 & 3.23 & 64.08 & 29.18 \\
$\gamma_{\max}$ & High Energy Cut-Off [$10^{5}$] & 4.42 & 5.54 & 5.03 & 13.77 & 6.60 \\
$\gamma_{\rm break}$ & Turn-over Energy [$10^{4}$] & 8.08 & 9.94 & 6.29 & 9.01 & 9.98 \\
$p$ & Lower Energy Spectral Slope & 1.74 & 1.92 & 1.87 & 1.92 & 1.65 \\
$p_1$ & Higher Energy Spectral Slope & 4.08 & 5.99 & 5.99 & 5.99 & 3.98 \\
$\tau_{\rm BLR}$ & Optical Depth & 1.00 & 0.99 & 0.94 & 1.00 & 1.00 \\
$R_{\rm BLR,in}$ & Inner Radius of BLR [$10^{17}$ cm] & 2 & 2 & 2 & 2 & 2 \\
$R_{\rm BLR,out}$ & Outer Radius of BLR [$10^{18}$ cm] & 1 & 1 & 1 & 1 & 1 \\
$L_{\rm Disk}$ & Disk Luminosity [$10^{44}$ erg s$^{-1}$] & 1.3 & 1.5 & 4.0 & 2.3 & 1.5 \\
$T_{\rm Disk}$ & Disk Temperature [$10^{3}$ K] & 5.19 & 5.31 & 5.42 & 5.40 & 5.67 \\
$R$ & Emission Region Size [$10^{16}$ cm] & 1.26 & 1.06 & 1.26 & 1.30 & 0.98 \\
$R_H$ & Emission Region Position [$10^{17}$ cm] & 3.97 & 4.10 & 3.95 & 3.92 & 4.54 \\
$B$ & Magnetic Field [G] & 0.94 & 0.81 & 1.90 & 1.88 & 0.60 \\
$\delta_D$ & Jet Bulk Factor & 23.31 & 19.72 & 13.03 & 18.30 & 23.69 \\
$\theta$ & Jet Viewing Angle [degree] & 2 & 2 & 2 & 2 & 2 \\
$z_{\rm cosm}$ & Redshift & 0.048 & 0.048 & 0.048 & 0.048 & 0.048 \\
\hline
\multicolumn{7}{c}{\textbf{Energy Densities}}\\
\hline
$U_{\rm BLR}$ & BLR Energy Density [$10^{-2}$ erg cm$^{-3}$] & 7.63 & 7.90 & 20.82 & 101.00 & 9.75 \\
$U_{\rm Disk}$ & Disk Energy Density [$10^{-4}$ erg cm$^{-3}$] & 2.29 & 2.50 & 7.46 & 9.19 & 2.79 \\
$U_e$ & Electron Energy Density [$10^{-4}$ erg cm$^{-3}$] & 1.98 & 2.60 & 12.58 & 0.18 & 7.15 \\
$U_B$ & Magnetic Field Energy Density [$10^{-2}$ erg cm$^{-3}$] & 6.22 & 12.89 & 8.95 & 14.07 & 0.99 \\
\hline
\multicolumn{7}{c}{\textbf{Jet Luminosities}}\\
\hline
$L_e$ & Jet Lepton Luminosity [$10^{41}$ erg s$^{-1}$] & 2.66 & 3.14 & 18.72 & 0.95 & 10.63 \\
$L_B$ & Jet Magnetic Field Luminosity [$10^{43}$ erg s$^{-1}$] & 8.34 & 15.52 & 13.32 & 75.02 & 1.48 \\
$L_{\rm Jet}$ & Total Jet Luminosity [$10^{43}$ erg s$^{-1}$] & 8.58 & 15.69 & 13.85 & 75.19 & 1.89 \\
\hline
\hline
\end{tabular}
}
\end{table*}

\begin{figure*}[ht!]
    \centering

    \begin{subfigure}[b]{0.43\textwidth}
        \centering
        \includegraphics[width=\textwidth]{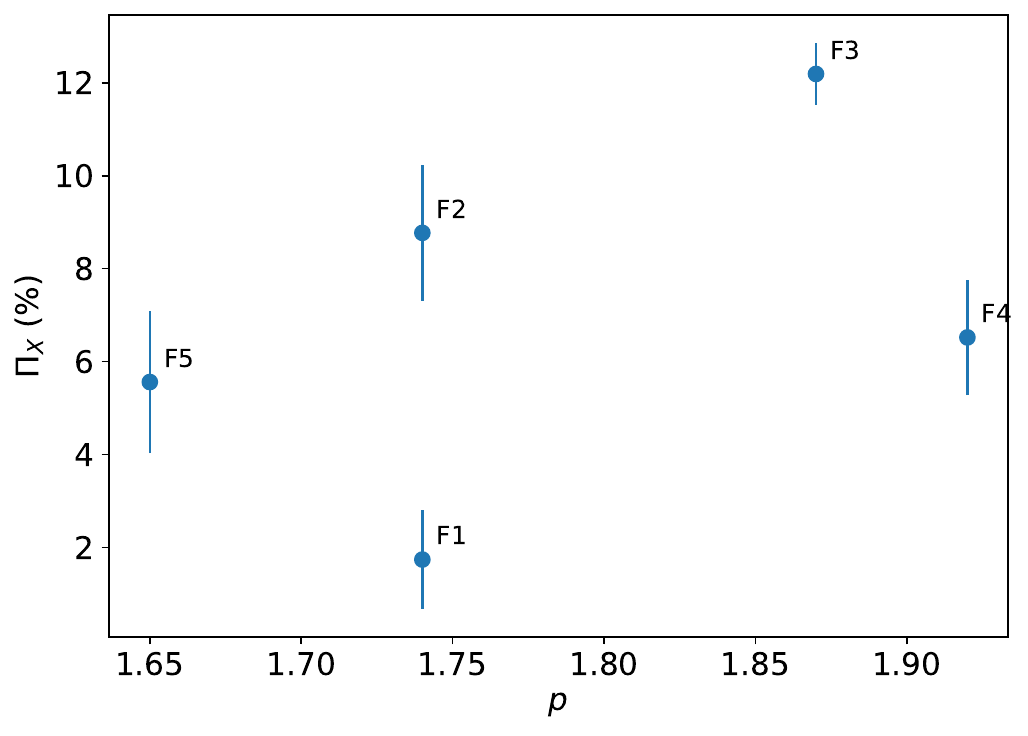}
        \caption{The figure shows the plot of Degree of polarization ($\Pi_X$ (\%)) vs lower energy spectral slope ($p$) for different flux states.}
        \label{fig:p_vs_pol}
    \end{subfigure}
    \hspace{0.04\textwidth}
    \begin{subfigure}[b]{0.43\textwidth}
        \centering
        \includegraphics[width=\textwidth]{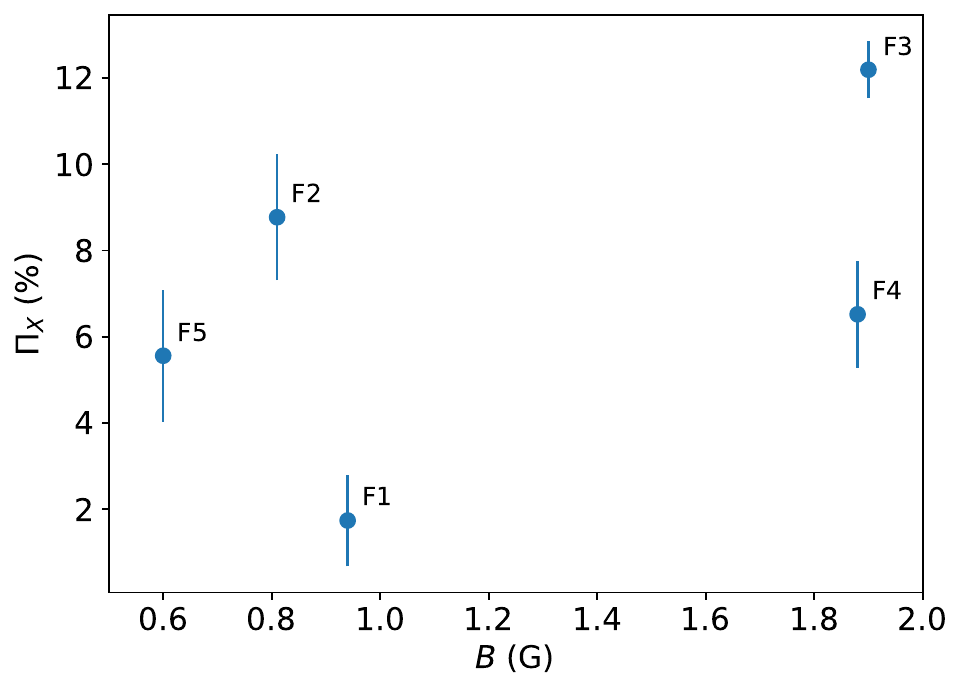}
        \caption{The figure shows the plot of Degree of polarization ($\Pi_X$ (\%)) vs magnetic field strength, $B (G)$ for different flux states.}
        \label{fig:B_vs_pol}
    \end{subfigure}

    \vspace{0.6cm}

    \begin{subfigure}[b]{0.43\textwidth}
        \centering
        \includegraphics[width=\textwidth]{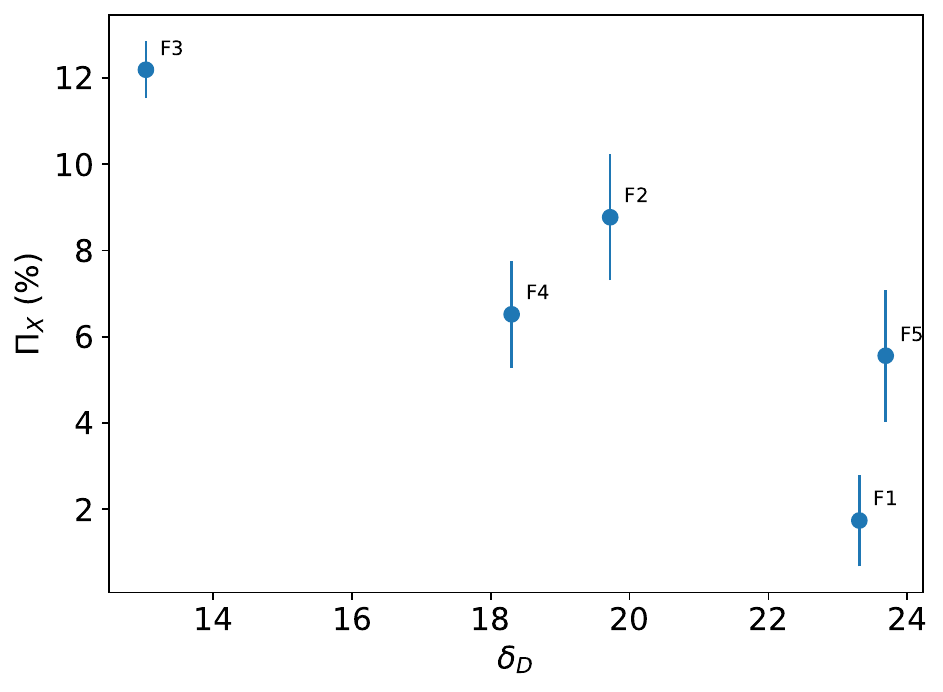}
        \caption{The figure shows the plot of Degree of polarization ($\Pi_X$ (\%)) vs Jet bulk factor ($\delta_D$) for different flux states.}
        \label{fig:bulkfactor_vs_pol}
    \end{subfigure}

    \caption{Correlation of the polarization degree on different parameters obtained from the SED modelling.}
    \label{fig:polarization_vs_parameters}
\end{figure*}

\section{Discussion and Conclusions }
High synchrotron peak blazar 1ES 1959+650 has been well studied across the wavebands. Recent IXPE observations have revealed the magnetic field structure and the particle acceleration mechanism in the source \citep{Errando_2024, Pacciani_2025}. We have reported the new polarimetric result of the HSP blazar in addition to the previous observations on 1ES 1959+650 and also we have modeled the broadband SED and obtained the jet parameters responsible for variations in the degree of polarization during various flux states. We detected a significant change in polarization degree as well as polarization angle during all the observations. Out of all the epochs, we observed the highest degree of polarization on August 14, 2023. The highest polarization could be the result of the highest magnetic field strength in the jet during that time period. In Fig~\ref{fig:B_vs_pol}, we show the variation of degree of polarization with the magnetic field estimated through the SED modeling. We observed a positive correlation (see Fig~\ref{fig:B_vs_pol}) which reveals that the higher magnetic field is required to produce a higher degree of polarization.  
Change in polarization degree could also be due to change on Bulk Lorentz Factor and turbulence in the jets. An increase in the Jet Bulk factor makes the jet move faster, which leads to an increase in the turbulence that may decrease the magnetic field strength. Exactly, similar result is observed when we plot the degree of polarization with respect to estimated Doppler factor from the SED modeling (Fig~\ref{fig:bulkfactor_vs_pol}). A clear anti-correlation is observed revealing lower polarization for the higher Doppler factor. We also plot the degree of polarization with the particle distribution index (see Fig~\ref{fig:p_vs_pol}) and observed a positive correlation suggesting softer index mostly produces higher polarization. 

We took the optical polarization data between 2008 and 2018. For the same time duration, we took the Swift-XRT data and plotted the light curve to find the correlation between the X-ray flux and optical polarization. We could not find the specific correlation between the X-ray flux and optical polarization. From the light curve (Fig. \ref{fig:multiwavelength}), it is clear that the source is less variable in gamma-ray and the high flux state in gamma-rays does not coincide with high X-ray and optical flux. Also the X-ray polarization measurement was missed when the source was high in the gamma-ray. The IXPE observations were mostly done in the low to moderate gamma-ray flux state. 
\begin{figure*}[ht!]
    \centering
    \includegraphics[width=0.45\textwidth]{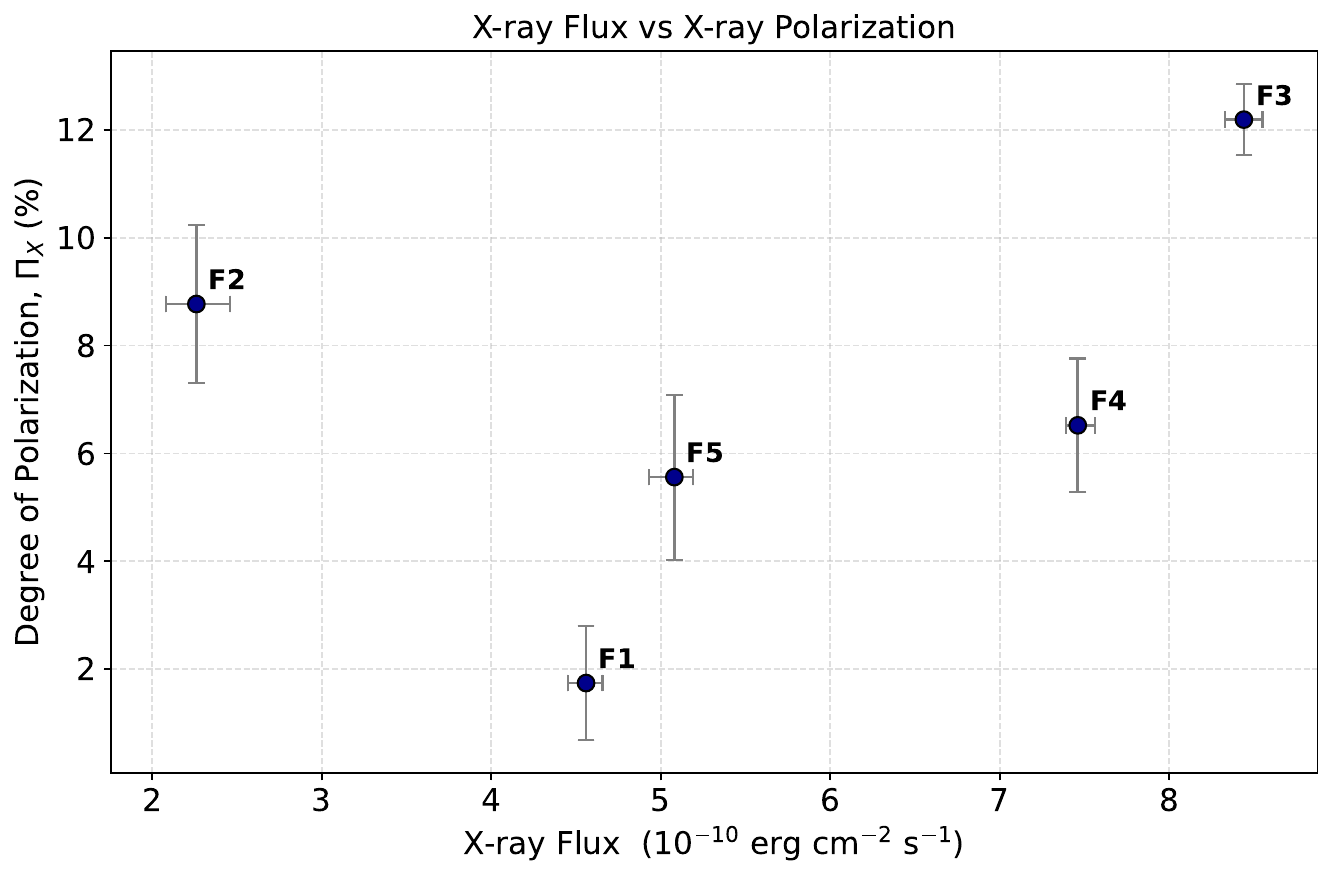}
    \caption{The plot shows the relation between X-ray flux and X-ray polarization.}
    \label{fig:x-ray flux and polarization}
\end{figure*}

We also found that the degree of polarization in case of optical band is lower as compared to the degree of polarization in case of X-ray band . It was found that on May, 2022 optical polarization was found to be $5 \%$, on June, 2022 it was $5.4 \%$, on October 2022 it was found to be $4.54 \%$ while during August 2023, it was approximately $6 \%$. Optical polarization data for 2024 and 2025 is not available but by comparing the previous trends we can say that degree of optical polarization is less than the degree of X-ray polarization \citep{Pacciani_2025}. In Fig~\ref{fig:x-ray flux and polarization}, we also compare the degree of polarization with the simultaneous X-ray flux and except October 2022 observation all other observation show a strong positive correlation. October 2022 observation which is state F2 in our case has lower X-ray flux but higher X-ray polarization and lower optical flux and lower optical polarization. 
This could be inferred that X-ray and optical radiations are emitted from different regions. The X-ray radiation is produced by rapidly cooling electrons near the acceleration region of the shock front, where the magnetic field is very strong, while optical radiation is produced by slowly cooling electrons far from the shock front, where the magnetic field is comparatively weaker. Various arguments could be given regarding the change in the polarization angle. Jets are believed to contain large-scale helical magnetic field so as the blob moves the magnetic field direction changes which could led to change in the polarization angle. Another possibility is the bends in the jet. Jet is not perfectly straight but bends in space which results in changing the angle between blob's polarization direction and line of sight of telescope during different time period. One more possibility is that, as there is a large time duration between the two events observed, the emission could have been taken from two different emission regions. In flux state F1, the magnetic field strength is higher as compared to F2, but the degree of polarization is lower. one of the possibility can be understood if we consider the jet to be divided into multiple cells. Overall polarization can be considered as the summation of polarization from all the cells, so overall polarization may decrease even if the magnetic field is higher.

Comparing the X-ray polarization with the jet parameters and the X-ray flux and optical flux and polarization, we have successfully defended the idea that the higher magnetic field can produce higher polarization and higher Doppler factor can suppress the polarization. In future, more simultaneous X-ray and optical polarization measurements for other sources are crucial to confirm this idea.

\begin{acknowledgments}
This research used data products provided by the IXPE Team (MSFC, SSDC, INAF, and INFN). This research makes use of the publicly available data from Fermi-LAT obtained from the FSSC data server and distributed by NASA Goddard Space Flight Center (GSFC). This work made use of data supplied by the UK Swift Science Data Centre at the University of Leicester. The data, software, and web tools obtained from NASA’s High Energy Astrophysics Science Archive Research Center (HEASARC), a service of GSFC, are used in this work. The authors acknowledge the support from the BHU IoE seed grant.
\end{acknowledgments}

\facilities{IXPE, Swift(XRT and UVOT), Fermi-LAT, ASAS-SN}

\bibliography{sample701}{}
\bibliographystyle{aasjournalv7}

\end{document}